\documentclass[9pt,a4paper,twocolumn]{extarticle}

\usepackage[a4paper,textwidth=508pt,textheight=682pt,columnsep=20pt,headheight=14pt,headsep=15pt,footskip=22pt]{geometry}
\usepackage{newtxtext,newtxmath}
\usepackage[T1]{fontenc}

\usepackage[authoryear]{natbib}
\bibpunct{(}{)}{;}{a}{}{,}

\DeclareRobustCommand{\VAN}[3]{#2}
\let\VANthebibliography\thebibliography
\def\thebibliography{\DeclareRobustCommand{\VAN}[3]{##3}\VANthebibliography}

\usepackage[pdfpagelabels=false]{hyperref}
\hypersetup{colorlinks=true,linkcolor=blue,citecolor=blue,filecolor=blue,urlcolor=blue,}

\newenvironment{keywords}{\par\vspace{0.5em}\noindent\textbf{Keywords:}~}{\par}

\usepackage{graphicx}
\usepackage{amsmath}
\usepackage{subcaption}
\usepackage{bm}
\usepackage[dvipsnames]{xcolor}
\usepackage{orcidlink}
\usepackage{xspace}

\newcommand{\shalf}[1]{$S_{{#1}}$}
\newcommand{\truncc}[1]{$\tilde{C}(\theta; {#1})$}
\newcommand{\truncs}[2]{$\tilde{S}_{#1; #2}$}
\newcommand{\lcdm}{\ensuremath{\Lambda}CDM\xspace}

\renewcommand{\d}{{\rm d}}
\newcommand{\uvec}[1]{{\bm {\hat{{#1}}}}}
\newcommand{\ensemble}[1]{\left\langle #1\right\rangle}

\newcommand{\eqnref}[1]{Eq.~(\ref{#1})}
\newcommand{\figref}[1]{Fig.~\ref{#1}}
\newcommand{\tabref}[1]{Table~\ref{#1}}
\newcommand{\secref}[1]{Sec.~\ref{#1}}
\newcommand{\appref}[1]{Appendix~\ref{#1}}

\definecolor{gold}{RGB}{218,165,32}
\definecolor{dark_brown}{RGB}{201, 67, 33}

\title{Lack of CMB Correlations in a Statistically Isotropic Universe}

\author{%
Akshank Tyagi\,\orcidlink{0009-0002-2757-1957},$^{1}$\thanks{E-mail: akshanktyagi@rrimail.rri.res.in}\hspace{0.4em}
Vaishali R\,\orcidlink{0009-0004-7856-9587},$^{1}$
Javier {Carr\'on Duque}\,\orcidlink{0000-0003-4554-395X},$^{2}$
Dipayan Mukherjee\,\orcidlink{0000-0002-5267-1944},$^{1}$
and Tarun Souradeep\,\orcidlink{0000-0003-3764-8102}$^{1,3}$
\\[1ex]
{\normalsize\begin{tabular}{@{}c@{}}
$^{1}$Raman Research Institute, C.~V.~Raman Avenue, Sadashivanagar, Bengaluru 560080, Karnataka, India\\
$^{2}$Instituto de F\'isica Te\'orica (IFT) UAM-CSIC, C/ Nicol\'as Cabrera 13-15, Campus de Cantoblanco UAM, 28049 Madrid, Spain\\
$^{3}$Inter-University Centre for Astronomy and Astrophysics (IUCAA), Ganeshkhind, Pune 411007, Maharashtra, India
\end{tabular}}
}

\date{7 December 2026}

\begin{document}

\twocolumn[
\begin{@twocolumnfalse}
\maketitle

\begin{abstract}

The unexpectedly low value of the two-point angular correlation function at large angular separations in the Cosmic Microwave Background (CMB) is one of the most persistent large-scale anomalies of the standard cosmological model. Quantified by the $S_{1/2}$ statistic, this anomaly has also been invoked as evidence for a violation of Statistical Isotropy (SI) in the CMB. 
We investigate this lack of correlations using Planck PR3 temperature maps and challenge claims that the low-$S_{1/2}$ anomaly indicates an SI violation.
Working in harmonic space, we show that the observed lack of large-angle correlations directly results from, and is equivalent to, low power in the quadrupole and octopole. We also assess how far an SI violation can minimise the expected \shalf{1/2} and see a weak increase in the probability of the observed anomaly for such non-SI models, which is significantly less than what SI models with low $C_2$ and $C_3$ can produce. Therefore, the \shalf{1/2} statistic remains a poor quantifier of any SI violation in the CMB. 
We also demonstrate that for the lower multipoles, the cut-sky pseudo-$C_\ell$ estimator exhibits a pronounced alignment-dependent bias. This effect is particularly relevant for the observed CMB sky, where the quadrupole plane and the unusually planar octopole are closely inclined, by $\approx 30^\circ$, to the Galactic cut. We demonstrate that this geometric coupling suppresses the recovered $C_2$ and $C_3$ in cut-sky simulated maps, thereby producing a correspondingly low $S_{1/2}$. This bias can substantially explain the increased significance of the lack-of-correlations anomaly on cut-sky compared to full-sky CMB, without requiring new physics or a statistically anisotropic CMB. 
\end{abstract}

\vspace{1.5em}
\end{@twocolumnfalse}
]
{\renewcommand{\thefootnote}{\fnsymbol{footnote}}\footnotetext[1]{E-mail: akshanktyagi@rrimail.rri.res.in}}

\section{Introduction} \label{sec:intro}

The cosmic microwave background (CMB) provides a unique and stringent test of the concordance \lcdm model of cosmology.
A central assumption of the concordance model is that the Universe is homogeneous and isotropic on large scales. Extended to the cosmological perturbations, this symmetry assumption suggests that the primordial perturbations are statistically homogeneous and isotropic, so that the statistical properties of the CMB are invariant under rotations.

Statistical isotropy (SI) of the CMB cannot be directly confirmed to arbitrary precision. However, several studies have attempted to quantify departures from SI in the CMB. More generally, a number of large-scale features of the CMB that are unexpected in \lcdm, called anomalies, have been reported in the literature, and these offer important tests of the assumptions underlying \lcdm. They include the low quadrupole, the parity asymmetry, the alignment of the quadrupole and octopole, the hemispherical power asymmetry and the lack of large-angle correlations \citep[see][for reviews]{schwarz_cmb_2016, kumar_aluri_is_2023}. These anomalies therefore test the concordance model. If they can be explained away through better data, masking, or estimators, the tension with the concordance model is removed; if they persist, they point either to new physics or to a rare statistical fluctuation within the concordance model.

In this work we revisit the lack of large-angle correlations anomaly: on the cut sky, CMB temperatures at points separated by more than $60^\circ$ are nearly uncorrelated, $C(\theta)\approx 0$.
This anomaly was first observed in COBE~\citep{1996ApJ...464L..25H} and was subsequently confirmed by WMAP~\citep{2003ApJS..148....1B, copi_no_2009} and Planck observations~\citep{copi_lack_2015, 2016A&A...594A..16P, 2020A&A...641A...7P}. This lack of correlation is typically quantified by the \shalf{1/2} statistic \citep{2003ApJS..148..175S}, which measures the deviation of the angular correlation function from zero over $60^\circ \leq \theta \leq 180^\circ$: 
\begin{equation}
    S_{1/2} = \int_{-1}^{1/2} [C(\theta)]^2 \, \d(\cos\theta).
    \label{eq:S_half}
\end{equation}
It has been noted that more than $99.7\%$ of \lcdm realisations have a larger \shalf{1/2} value than that of the observed cut-sky CMB \citep{2003ApJS..148..175S, copi_uncorrelated_2007, copi_no_2009, 2020A&A...641A...7P}.
This rarity, together with its persistence across different experiments, is what makes the observed low \shalf{1/2} a prominent CMB anomaly.

The lack of angular correlation has been investigated extensively over the past two decades \citep{hajian_analysis_2007, efstathiou_large-angle_2010, pontzen_cut-sky_2010, rassat_removal_2013, gruppuso_two-point_2014, copi_lack_2015}, using a variety of datasets, masks, estimators and statistical frameworks.
However, there is no consensus on its origin.
\citet{copi_no_2009} (hereafter CHSS09) and subsequent studies \citep{copi_large-angle_2010, copi_lack_2015, jones_strong_2026} have argued that the anomaly is a signature of SI violation in the observed CMB sky.

The missing large-angle correlations have also been examined for its relationship to the broader family of large-angle CMB anomalies: the low-quadrupole power \citep{knight_low_2017, copi_no_2009}; parity asymmetry \citep{kim_lack_2011, 2018PDU....20...49G}; quadrupole-octopole alignment \citep{2007PhRvD..75j3002R, 2011APh....34..591S}. 
\citet{muir_covariance_2018} studied these anomalies jointly, computing the full covariance structure of eight representative large-angle CMB features, including \shalf{1/2}, quadrupole power ($C_2$) and octopole power ($C_3$), and performing a principal component analysis for them. They found that anomalies derived from the power spectrum are not independent effects. 
Recently, \citet{jones_strong_2026} found that the four large-scale anomalies (including the lack of large-angle correlations) occurring simultaneously are highly unlikely in the \lcdm model (combined $p$-value of order $10^{-8}$), which they interpret as a signal of SI violation.\footnote{This interpretation has been contradicted by \citet{guth_statistical_2026} based on the look-elsewhere effect. They also briefly state in their work that \shalf{1/2} does not measure SI violation, which we expand upon. }

The sensitivity of \shalf{1/2} to the Galactic mask has also been a long-standing point of contention. \citet{efstathiou_large-angle_2010} argued that the low values arise from sub-optimal cut-sky estimators due to the applied mask, a claim contested by \citet{copi_large-angle_2010, copi_lack_2015}. \citet{gruppuso_two-point_2014} showed that larger masks yield systematically lower \shalf{1/2} and lower $p$-values. \citet{herold_nearly_2026} found the anomaly becomes less significant when a minimal $\sim 1\%$ mask is applied on their foreground-cleaned maps. \citet{pontzen_cut-sky_2010} proposed a physical mechanism: the planarity of the quadrupole and the octopole, together with their alignment to the Galactic plane, removes power at $\ell = 2, 3$ when the plane is masked.

The objective of this work is twofold. 
First, we test the claim that the lack of large-angle correlations implies SI violation. To do so, we examine the anomaly in harmonic space. We compute the contributions to \shalf{1/2} from the power in individual multipoles, and develop an analytic formalism for minimising \shalf{1/2} over a set of multipoles. With these, we show that the observed lack of large-angle correlations measured by \shalf{1/2} is equivalent to the lack of power in the quadrupole and octopole, and the observed low \shalf{1/2} can be explained in an SI framework.
Our results contradict the following arguments, commonly made for the anomaly indicating SI violations in the CMB:
\begin{enumerate}
    \item The low value of \shalf{1/2} is not primarily due to low power in a few multipoles, i.e., the lack of large-angle correlations is distinct from the lack of large-angle power \citep{copi_no_2009, 2022JHEAp..34...49A}; addressed in \secref{sec:minimise} and \secref{sec:SI_shalf}.
    \item The contributions of $\ell = 2$ to $5$ to the correlation at $\theta > 60^\circ$ cancel those of all higher multipoles. Such a cancellation would require the low-$\ell$ $C_\ell$ to be \emph{tuned} to the higher multipoles, which breaks their independence and hence violates SI \citep{schwarz_cmb_2016, 2022JHEAp..34...49A, jones_strong_2026}. The basis of this inference does not seem to hold and is addressed in \secref{sec:minimise}.
    \item Adjusting the theoretical values of $\mathcal{C}_\ell$ to minimise \shalf{1/2} does not increase the probability of the observed \shalf{1/2}, since cosmic variance in SI simulations does not preserve low values of \shalf{1/2} \citep{copi_no_2009, copi_lack_2015}; addressed in \secref{sec:SI_shalf}.
\end{enumerate}
We also test the converse: if the \lcdm power spectrum is kept fixed, how far can an SI violation alone reduce \shalf{1/2}? We optimise over Gaussian statistically anisotropic (nSI) CMB models, where the $a_{\ell m}$ are allowed to correlate across both $\ell$ and $m$. The model that produces the lowest expected value of \shalf{1/2} raises the probability of the observed cut-sky value only slightly, far less than lowering $C_2$ and $C_3$ does. This shows that \shalf{1/2} is only weakly sensitive to an SI violation.

Second, we revisit the role of the galactic mask on the observed low \shalf{1/2}. The large-angle power and correlations of the observed CMB are dominated by the region near the Galactic plane \citep{2004PhRvD..69f3516D, hajian_analysis_2007, zhang_isotropy_2012}.
Since \shalf{1/2} is set by $C_2$ and $C_3$, the galactic cut could suppress their recovered values and so lower \shalf{1/2} as well, and could explain why \shalf{1/2} depends on the size of the mask \citep{gruppuso_two-point_2014, herold_nearly_2026}. 
This possibility is often set aside based on the following arguments:
\begin{enumerate}
    \item Since the foreground-cleaned or reconstructed full-sky $\hat{C}^{\rm (FS)}(\theta)$, which is not anomalously small, is dominated by pixels inside the masked region, the cut-sky $\hat{C}^{\rm (M)}(\theta)$ is taken as the more reliable measurement \citep{copi_no_2009}.
    \item An arbitrarily placed mask is unlikely to suppress the correlations in a given $\theta$ range, or the power in $C_\ell$, because the cut-sky estimators are unbiased \citep{copi_no_2009, natale_is_2019}.
\end{enumerate}
Our results, presented in \secref{sec:masks}, point towards a definite mask-induced suppression of \shalf{1/2}, contradicting these arguments.
Using ensemble simulations, we show that non-optimal estimators like pseudo-$C_\ell$ are sensitive to the alignment between the mask and the multipole plane, and therefore are \emph{biased} while recovering power in the lowest multipoles. This bias is largest when the applied cut covers the multipole plane, and it suppresses the recovered $C_2$ and $C_3$ relative to their full-sky values. This is important for the observed sky, where the quadrupole plane and the unusually planar octopole are inclined by $\approx 30^\circ$ to the Galactic cut \citep{Copi:2013jna}. The cut-sky $\hat{C}(\theta)$ is therefore not the more reliable measurement. The observed reduction in \shalf{1/2} from the full to the cut sky is consistent with the ensemble simulations within $1- 1.7\sigma$, without invoking new physics or SI violation. Therefore, the applied mask, not the underlying CMB, can source an SI violation in the cut-sky map. This is consistent with the findings of \citet{pontzen_cut-sky_2010}, \citet{gruppuso_two-point_2014} and \citet{herold_nearly_2026}.

The paper is organised as follows. In \secref{sec:correlation_function}, we introduce the CMB angular correlation function and the \shalf{\mu = 1/2} statistic. In \secref{sec:datasets}, we describe the data, simulations, and methodology; in \secref{sec:results}, we present our results; and in \secref{sec:Conclusion}, we conclude.

\section{Angular Correlation Function and \texorpdfstring{\shalf{\mu}}{S-u}}\label{sec:correlation_function} 

We define the CMB temperature anisotropies as $\Delta T(\uvec{n})$, where $\uvec{n} = (\theta, \phi)$ denotes a direction on the sky, and the monopole and kinematic dipole have been subtracted. For Gaussian anisotropies, the field is fully characterised by its two-point correlation function (2pcf),
\begin{equation}
    \mathcal{C}(\uvec{n}_1, \uvec{n}_2) \equiv \ensemble{\Delta T(\uvec{n}_1)\, \Delta T(\uvec{n}_2)},
    \label{eq:2pcf_general}
\end{equation}
where $\ensemble{\cdot}$ denotes the ensemble average. Statistical isotropy (SI) reduces the 2pcf to $\mathcal{C}(\uvec{n}_1, \uvec{n}_2) = \mathcal{C}(\uvec{n}_1 \cdot \uvec{n}_2) = \mathcal{C}(\cos\theta)$, the angular correlation function. 
Throughout this paper, we use $C(\theta)$ to denote the correlation function for a single full-sky realisation, $\mathcal{C}(\theta) =  \ensemble{C(\theta)}$.

In spherical harmonic space, $\Delta T(\uvec{n}) = \sum_{\ell, m} a_{\ell m}\, Y_{\ell m}(\uvec{n}),$
where the $a_{\ell m}$ are the spherical harmonic coefficients. 
Under SI, different harmonic modes are uncorrelated, and the covariance is diagonal,
\begin{equation}
 \ensemble{a_{\ell m}\, a^{*}_{\ell' m'}} \equiv \Gamma_{\ell m ,\ell' m'} = \mathcal{C}_\ell\, \delta_{\ell\ell'}\, \delta_{mm'},
 \label{eq:alm_cov}
\end{equation}
where $\mathcal{C}_\ell$ is the widely used angular power spectrum (APS), and $\mathbf{\Gamma}$ is the harmonic covariance matrix.\footnote{Bold symbols denote matrices, with elements given by the corresponding indexed symbols.}

The statistically isotropic two-point correlation function, for any full-sky realisation, admits the Legendre expansion in terms of the APS,
\begin{equation}
    {C}(\theta) = \frac{1}{4\pi} \sum_{\ell=2}^{\infty} (2\ell+1)\, {C}_\ell\, P_\ell(\cos\theta),
    \label{eq:Legendre_expansion}
\end{equation}
where $P_\ell$ are Legendre polynomials. The sum begins at $\ell=2$, since the monopole ($\ell=0$) and the dipole ($\ell=1$) are removed by construction; starting the sum instead at $\ell_{\min}$, we define the \emph{truncated} correlation function, \truncc{\ell_{\min}},  which is the contribution to the angular correlation function from all multipoles $\ell \geq \ell_{\min}$, i.e.,  ${C}_\ell = 0\ \forall\ \ell < \ell_{\min}$. The usual correlation function of \eqnref{eq:Legendre_expansion} then corresponds to $\tilde{C}(\theta;2)$.

\subsection{Quantifying the lack of large-angle correlations}
\label{sec:s_mu}
\citet{2003ApJS..148..175S} first quantified the low angular correlation at large separations ($\theta \geq 60^\circ$) in the WMAP first-year temperature maps through the statistic
\begin{equation}
    S_{\mu} = \int_{-1}^{\mu} [C(\theta)]^2 \d(\cos\theta),
    \label{eq:S_mu}
\end{equation}
with $\mu = \cos 60^\circ = 1/2$, which measures the deviation of $C(\theta)$ from zero over $60^\circ \leq \theta \leq 180^\circ$. The choice $\mu = 1/2$ is \emph{a posteriori}: it was fixed after the anomaly was noticed, not motivated by theory.\footnote{Letting $\mu$ vary freely \citep{2016A&A...594A..16P, schwarz_cmb_2016} avoids this choice but reintroduces a look-elsewhere effect from scanning over $\mu$; the Planck collaboration found a global $p$-value of order $2\%$ for the resulting \shalf{\mu} \citep{2016A&A...594A..16P}.} We define all quantities in this section for a general $\mu$, and specialize to the \shalf{1/2} statistic in our results.

In terms of $C_\ell$, \shalf{\mu} is defined as \citep{copi_no_2009, copi_lack_2015, pontzen_cut-sky_2010}:
\begin{equation}
    S_{\mu} = \sum_{\ell,\ell'=2}^{\ell_{\max}} C_\ell\, I_{\ell\ell'}(\mu)\, C_{\ell'} = \mathbf{C}^{T} \mathbf{I}(\mu)\, \mathbf{C},
    \label{eq:s_mu_quadratic}
\end{equation}
where $\mathbf{C} = (C_2, \ldots, C_{\ell_{\max}})^T$ and the elements of $\mathbf{I}(\mu)$ are
\begin{align}
    I_{\ell\ell'}(\mu) &= \frac{(2\ell+1)(2\ell'+1)}{(4\pi)^2}\, \mathscr{I}_{\ell\ell'}(\mu),
    \label{eq:I_ll_matrix} \\
    \mathscr{I}_{\ell\ell'}(\mu) &= \int_{-1}^{\mu} P_\ell(x)\, P_{\ell'}(x)\, \d x .
    \label{eq:legendre_integral}
\end{align}
For sufficiently large $\ell_{\max}$, \shalf{\mu} is only weakly dependent on it. We use $\ell_{\max} = 100$ throughout \citep{copi_lack_2015} which fixes \shalf{1/2} to within $\sim 0.1\%$. 
Since \shalf{\mu} is quadratic in $C_\ell$, we denote the summand term of \eqnref{eq:s_mu_quadratic} as 
$\mathcal{S}_{\ell\ell'}(\mu) = C_\ell\, I_{\ell\ell'}(\mu)\, C_{\ell'}.$
This lets us decompose \shalf{\mu} as the matrix of pairwise contributions from individual multipoles, aiding in identifying how individual multipoles and their couplings contribute to the total value of \shalf{\mu} (\figref{fig:s_half_matrix}).

We also define the \emph{truncated} \shalf{1/2} statistic, which receives contributions only from multipoles $\ell \geq \ell_{\min}$,
\begin{equation}
    \tilde{S}_{\mu;\ell_{\min}} = \int_{-1}^{\mu} [\tilde{C}(\theta; \ell_{\min})]^2 \, \d(\cos\theta) = \sum_{\ell,\ell' \geq \ell_{\min}}^{\ell_{\max}} C_\ell\, I_{\ell\ell'}(\mu)\, C_{\ell'}.
    \label{eq:S_mu_tilde}
\end{equation}
It measures the deviation of $C(\theta)$ from zero once all multipoles $\ell < \ell_{\min}$ are removed, and \truncs{\mu}{2} is the usual \shalf{\mu} of \eqnref{eq:S_mu}.

The contributions to \shalf{\mu} from a particular multipole, $\ell = \ell^*$, can be identified by splitting \shalf{\mu} into three terms:
\begin{equation}
    S_\mu(C_{\ell^*}) = I_{\ell^* \ell^*}(\mu)\, C_{\ell^*}^2 + 2\, C_{\ell^*}\, \bar{V}_{\ell^*}(\mu) + \bar{S}_{\mu;\ell^*},
    \label{eq:S_mu_Ck}
\end{equation}
where $C_{\ell^*}$ is the amplitude of the \emph{active} multipole. The first term is the auto-contribution of $C_{\ell^*}$, the second is its cross-contribution with all other multipoles through $\bar{V}_{\ell^*}(\mu)$ and the third term is independent of $C_{\ell^*}$,
\begin{equation}
    \bar{V}_{\ell^*}(\mu) = \sum_{\substack{\ell=2 \\ \ell \neq \ell^*}}^{\ell_{\max}} I_{\ell \ell^*}(\mu)\, C_\ell, 
    \qquad
    \bar{S}_{\mu;\ell^*} = \sum_{\substack{\ell,\ell'=2 \\ \ell,\ell' \neq \ell^*}} ^{\ell_{\max}} C_\ell\, I_{\ell\ell'}(\mu)\, C_{\ell'}.
\end{equation}

\section{Datasets, Simulations and Methodology} \label{sec:datasets}

We use the Planck PR3 full-mission foreground-cleaned SMICA temperature map\footnote{\texttt{COM\_CMB\_IQU-smica\_2048\_R3.00\_full.fits}}, with the monopole and dipole removed, and the Planck Common mask\footnote{\texttt{COM\_Mask\_CMB-common-Mask-Int\_2048\_R3.00.fits}} (UT78) \citep{2020A&A...641A...4P}. The Planck SMICA map and mask are downgraded in harmonic space from $N_{\rm side}^{{}^{\rm in}} = 2048$ to $N_{\rm side}^{{}^{\rm out}} = 64$, using \texttt{Healpy}'s \citep{2005ApJ...622..759G} \texttt{harmonic\_ud\_grade} function,\footnote{\url{https://healpy.readthedocs.io}} which rescales the coefficients and truncates them at $\ell_{\max}^{{}^{\rm out}} = 3N_{\rm side}^{{}^{\rm out}} - 1$,
\begin{equation}
    \hat a_{\ell m}^{{}^{\rm out}} = \frac{p_\ell^{{}^{\rm out}}\,b_\ell^{{}^{\rm out}}}{p_\ell^{{}^{\rm in}}\, b_\ell^{{}^{\rm in}}}\, \hat a_{\ell m}^{{}^{\rm in}},
\end{equation}
where $p_\ell$ is the \texttt{HEALPix} pixel window and $b_\ell$ is the Gaussian beam with FWHM defined at the given resolutions, following \citet{2016A&A...594A..16P}. We downgrade the mask in the same way and then convert it back to binary with a threshold of $>0.9$. Downgrading the common mask ($\rm UT78$) to $N_{\rm side} = 64$ increases the sky fraction covered by the mask from $22\%$ to about $29\%$; we denote this downgraded common mask as $\rm CM$ or $\rm UT71$. We also use the isolated Galactic cut from UT71 (largest connected patch in the mask), which covers about $26\%$ of the sky, and denote it as UGC74. \tabref{tab:nside_summary} provides the resulting sky fractions for the common mask downgraded to various resolutions and the corresponding Galactic cut.

The fiducial power spectrum, $\mathcal{C}_\ell^{\Lambda{\rm CDM}}$, is produced using \texttt{CAMB}\footnote{\url{https://camb.info/}
} \citep{2000ApJ...538..473L} from the Planck 2018 best-fit cosmological parameters \citep{2020A&A...641A...6P}.

\subsection{Estimators of the angular power spectrum} \label{sec:Estimators}

The estimators of APS ($\hat C_\ell$) and the subsequent reconstruction of $\hat C(\theta)$, i.e., the angular correlation of the observed CMB, rely on global spherical harmonic decompositions and are sensitive to foreground masking, mode coupling due to this masking, instrument noise, scanning patterns, non-circular beam effects, and incomplete sky coverage. Here, we describe some of the estimators used.

\textbf{Pseudo-$C_\ell$ (PCL):} When a sky map is observed only over a masked (cut) region, the spherical-harmonic coefficients one can directly compute are not the true ${a}_{\ell m}$ but the \emph{pseudo}-multipoles $\hat{a}^W_{\ell m}$, obtained by transforming the masked map ${T}^{W}(\uvec{n}) = W(\uvec{n})\, T(\uvec{n})$, where $W(\uvec{n})$ is the mask window function. The resulting pseudo power spectrum,
\begin{equation}
    \hat{C}^W_\ell = \frac{1}{2\ell+1}\sum_{m=-\ell}^{\ell} |\hat{a}^W_{\ell m}|^2,
    \label{eq:pcl_def}
\end{equation}
is a biased estimator of the true $C_\ell$, since masking couples power between different multipoles. Its ensemble expectation value is related to the full-sky spectrum through the mode-coupling matrix $M_{\ell\ell'}$,
\begin{equation}
    \langle \hat{C}^W_\ell \rangle = \sum_{\ell'} M_{\ell\ell'}\, \mathcal{C}_{\ell'},
    \label{eq:pcl_coupling}
\end{equation}
where $M_{\ell\ell'}$ is determined entirely by the power spectrum of the mask and the Wigner $3j$-symbols. An unbiased estimate of the underlying $C_\ell$ is then recovered by inverting this coupling matrix, $\hat{C}_\ell = \sum_{\ell'} M^{-1}_{\ell\ell'}\,\hat{C}^W_{\ell'}$ -- the MASTER algorithm \citep{2002ApJ...567....2H}. While computationally efficient and widely used, this approach only corrects the spectrum on average (in an ensemble sense) and does not account for the full, realisation-dependent correlations between multipoles induced by the mask. It is also not an \emph{optimal} estimator, i.e., it does not yield the minimum-variance estimate of $C_\ell$. 

Our analysis primarily uses PCL to estimate the full-sky $(\hat C_\ell^{\rm (FS)})$ and the cut-sky power spectrum $(\hat C_\ell^{\rm(M)})$ for SMICA and simulated maps, implemented using \texttt{NaMaster} \citep{2019MNRAS.484.4127A}.\footnote{Code:  \url{https://github.com/LSSTDESC/NaMaster}; \citet{2023ascl.soft07048A} } The PCL power spectra are corrected for the beam and pixel window functions before use.

\textbf{Real-space estimators:}
The angular correlation function on the cut sky can be computed directly using pixel-based estimators: conventional pair-counting \citep{2020A&A...641A...7P}, the harmonic shortcut of \texttt{PolSpice} \citep{2001ApJ...548L.115S, 2004MNRAS.350..914C}, or the uniform rotational-averaging method of \citet{2026arXiv260504983R}. These real-space estimators are also non-\emph{optimal}, and are in fact equivalent to the pseudo-$C_\ell$ correction described above, as shown in Appendix B of \citet{pontzen_cut-sky_2010}. 

\textbf{Quadratic Maximum Likelihood (QML):} The QML estimator constructs the minimum-variance, unbiased estimate of $C_\ell$ directly from the observed masked map via a quadratic combination of the data. Unlike PCL, QML accounts for mode coupling through the full pixel covariance rather than an ensemble average, and saturates the Cram\'er--Rao bound, so it is optimal. We do not implement our own QML power spectrum estimator and instead use Planck's public PR3 cut-sky QML power spectrum, $\hat C_\ell^{\rm QML}$ \citep{2020A&A...641A...5P},\footnote{\texttt{COM\_PowerSpect\_CMB-TT-full\_R3.01.txt}} as a proxy for the full-sky APS \citep{muir_covariance_2018}.

\subsection{Simulations} \label{sec:simulations}

We generate $10^6$ noiseless Gaussian SI CMB maps from the fiducial \lcdm power spectrum using \texttt{Healpy}'s \texttt{Synfast} function at $N_{\rm side}=64$. Each map is analysed both on the full sky and after applying the downgraded UT71 common mask, and the corresponding PCL power spectra are estimated. We then compute \shalf{1/2} using \eqnref{eq:s_mu_quadratic}, obtaining its distribution for each case. We also generate analogous SI map ensembles for other underlying APS, including the full-sky and cut-sky SMICA PCL spectra and the Planck QML spectrum. For these ensembles, the cut-sky PCL \shalf{1/2} distribution is shifted significantly towards higher values relative to the full-sky distribution (\figref{fig:masked_S_half_dist}). This shift arises because \shalf{1/2} is a biased quantity: applying a mask systematically biases its cut-sky average towards larger values; see \appref{app:shalf_mask}. Together with the results presented in \secref{sec:masks}, this motivates our use of full-sky values from the simulated ensembles to assess the statistical significance of the observed anomaly; cut-sky values are also quoted.

\subsection{\emph{Chimera} APS and maps} \label{sec:Chimera_APS}

To test whether the low observed $C_2$ and $C_3$ and their orientations can be reproduced under the mask, we construct the \emph{Chimera} angular power spectra in which the quadrupole and octopole are fixed to the observed cut-sky  SMICA PCL values and all higher multipoles are \lcdm, i.e., $\mathcal{C}_\ell^{\rm \chi} = \hat{C}_\ell^{\rm SMICA(CM)}$ for $\ell = 2, 3$ and $\mathcal{C}_\ell^{\Lambda{\rm CDM}}$ for $\ell > 3$. We simulate $10^6$ SI map realisations from this \emph{Chimera} APS.

We also define \emph{Chimera} maps: CMB sky maps where the shapes and orientations of a particular multipole are held fixed by modifying the $a_{\ell m}$ for the desired $\ell$ in \lcdm SI maps through: 
\begin{equation}
    a_{\ell m}^{\rm \chi_m} = \sqrt{\frac{{C}_\ell^{\rm \chi}}{\hat{C}_\ell^{\rm \, SMICA(FS)}}}\; \hat a_{\ell m}^{\rm \, SMICA(FS)}, 
\end{equation}
and their amplitudes ${C}_\ell^{\rm \chi_m}$ are drawn from a $\chi^2_{2\ell+1}$ distribution about the full-sky SMICA amplitudes, $\hat{C}_\ell^{\rm SMICA(FS)}$.
The \emph{Chimera} maps are not statistically isotropic since the orientation of the $\ell^{\rm th}$ multipole is fixed, while the rest of the multipoles are freely (isotropically) aligned on the sky. We can also randomly rotate the $a_{\ell m}^{\rm \chi_m}$ to have the $\ell^{\rm th}$ multipole randomly oriented on the sky while preserving the observed multipole shape, e.g., the planar octopole (\secref{sec:masks}). We generate $10^6$ \emph{Chimera} map realisations and measure their full-sky and cut-sky pseudo-$C_\ell$ (with UT71).

\subsection{Optimising statistical anisotropy to lower \texorpdfstring{$\ensemble{S_{1/2}}$}{expected S-half} }\label{sec:method_si_opt}

Although this work focuses on assessing whether the anomaly can be alleviated under the assumption of SI, we also assess how much statistical anisotropy (nSI) alone can lower \shalf{1/2}, without modifying the mean APS. To this end, we consider a general zero-mean Gaussian CMB temperature field and relax the SI assumption on its harmonic covariance matrix $\bm{\Gamma}$ (\eqnref{eq:alm_cov}). We consider any Hermitian positive semidefinite (PSD) matrix ($\mathbf{\Gamma} \succeq 0$) satisfying the reality condition $a_{\ell,-m} = (-1)^m a^*_{\ell m}$ and with a fixed APS,
$ \mathcal{C}_\ell \equiv \ensemble{\hat{C}_\ell} = \frac{1}{2\ell+1}\operatorname{tr}\!\big(\mathbf{\Gamma}^{(\ell\ell)}\big),$
where $\mathbf{\Gamma}^{(\ell\ell')}$ is the $(2\ell+1)\times(2\ell'+1)$ block of $\mathbf{\Gamma}$ coupling multipoles $\ell$ and $\ell'$. 

In order to generate realisations of the CMB temperature field and compute $p$-values, one needs to specify the full harmonic covariance $\mathbf{\Gamma}$. Among all such nSI models, we look for the one that minimises the expected value $\ensemble{\hat{S}_{1/2}}$. Taking the ensemble average of \eqnref{eq:s_mu_quadratic} yields
\begin{equation}
    \ensemble{\hat{S}_{1/2}} = \boldsymbol{\mathcal{C}}^{T}\mathbf{I}(1/2)\,\boldsymbol{\mathcal{C}} + \operatorname{tr}\!\big[\mathbf{K}\,\mathbf{I}(1/2)\big],
    \label{eq:s12_expectation}
\end{equation}
where the first term is $S_{1/2}[\mathcal{C}(\theta)] 
$, i.e., \shalf{1/2} of the mean correlation function and depends only on the underlying APS. The second term is the bias in $\hat S_{1/2}$ and depends on the APS covariance matrix, $K_{\ell\ell'} \equiv \mathrm{Cov}(\hat{C}_\ell,\hat{C}_{\ell'})$. Note that \eqnref{eq:s12_expectation} is the harmonic-space form of \eqnref{eq:S_half_bias}. 

With the $\mathcal{C}_\ell$ fixed, nSI can therefore change $\ensemble{\hat{S}_{1/2}}$ only through $\mathbf{K}$. For real Gaussian fields,
\begin{equation}
    K_{\ell\ell'} = \frac{2}{(2\ell+1)(2\ell'+1)}\,\big\|\mathbf{\Gamma}^{(\ell\ell')}\big\|_F^2 \geq 0,
    \label{eq:sigma_from_gamma}
\end{equation}
where $\|\mathbf{\Gamma}^{(\ell\ell')}\|_F^2 \equiv \operatorname{tr}[(\mathbf{\Gamma}^{(\ell\ell')})^\dagger \mathbf{\Gamma}^{(\ell\ell')}]$ is the squared Frobenius norm of the block (i.e., the sum of the absolute squares of all its elements).
Since $\mathbf{\Gamma}^{(\ell\ell)} \succeq 0$ has fixed trace $(2\ell+1)\mathcal{C}_\ell$, positive semidefiniteness and the Cauchy--Schwarz inequality establish the lower and upper bounds on the diagonal elements:
\begin{equation}
    K^{\rm SI}_{\ell\ell} \equiv \frac{2\mathcal{C}_\ell^2}{2\ell+1} \leq K_{\ell\ell} \leq 2\mathcal{C}_\ell^2,
    \label{eq:diag_bounds}
\end{equation}
with the lower bound saturated iff $\mathbf{\Gamma}^{(\ell\ell)}$ is isotropic and the upper bound saturated iff $\mathbf{\Gamma}^{(\ell\ell)}$ has rank~1 (i.e., all power at a given multipole is concentrated in a single eigenmode, or equivalently all non-zero $m$ modes are perfectly correlated). These bounds, together with $K_{\ell\ell'} \geq 0$, are the constraints on $\mathbf{K}$. 

We minimise $\operatorname{tr}[\mathbf{K}\,\mathbf{I}(1/2)]$ over $2 \leq \ell \leq \ell_{\max} = 20$ (which sets the characteristic magnitude of \shalf{1/2} due to the $\ell^{-3}$ scaling in \secref{sec:low_multipole_depend}) using two complementary formulations:
\begin{enumerate}
    \item \emph{Semidefinite programming (SDP) in the space of covariance matrices $\mathbf{K}$:} We minimise $\operatorname{tr}[\mathbf{K}\,\mathbf{I}(1/2)]$ over symmetric PSD matrices with non-negative entries $(\mathbf{K} \succeq 0, K_{\ell\ell'} \geq 0)$ satisfying the physical diagonal bounds of \eqnref{eq:diag_bounds}. The SDP problem is solved with \texttt{COSMO} \citep{cosmo} via \texttt{JuMP} \citep{jump}. This yields a strict lower bound on all Gaussian models since no model can achieve a lower expected \shalf{1/2} than the SDP solution. However, not every such $\mathbf{K}$ can be realised by an underlying harmonic covariance matrix $\mathbf{\Gamma} \succeq 0$.
    \item \emph{Direct optimisation over physically realisable Gaussian covariances $\mathbf{\Gamma}$:} Writing the harmonic covariance matrix $\Gamma_{\ell m, \ell' m'}$, which is an $N\times N$ matrix ($N = \sum_{\ell=2}^{\ell_{\max}}(2\ell+1) = 437$), in the orthonormal real spherical-harmonic basis (which automatically enforces the reality condition) we get $\mathbf{\Gamma}_{\mathrm{real}} = \mathbf{V}\mathbf{V}^T$, where $\mathbf{V} \in \mathbb{R}^{N\times N}$ is composed of multipole blocks $\mathbf{V}_\ell \in \mathbb{R}^{(2\ell+1)\times N}$, each with fixed Frobenius norm $\|\mathbf{V}_\ell\|_F^2 = (2\ell+1)\mathcal{C}_\ell$. This ensures $\mathbf{\Gamma}_{\mathrm{real}} \succeq 0$ and preserves the fixed mean APS. Then, we minimise the objective function, $\operatorname{tr}[\mathbf{K}\,\mathbf{I}(1/2)]$ to obtain an optimal harmonic covariance matrix which minimises the expected value of $\hat{S}_{1/2}$.\footnote{The function to optimise is non-convex in $\mathbf{\Gamma}_{\mathrm{real}}$ due to the negative off-diagonal entries of $\mathscr{I}_{\ell\ell'}(1/2)$, so standard convex quadratic programming does not apply. We minimise it directly via Riemannian Barzilai--Borwein gradient descent. As a validation check, we also solve the strictly convex quadratic program obtained when $\mathbf{\Gamma}$ is diagonal in $m$, $\Gamma_{\ell m,\ell' m'} \propto \delta_{mm'}$ (i.e., axisymmetric), with a difference of expected values in \shalf{1/2} below $0.4\%$.}
\end{enumerate}

\section{Results} \label{sec:results}

In this section, we discuss two key aspects: first, we examine the relation between low multipole power (specifically the quadrupole and octopole) and the lack of large-angle correlations and determine if the anomaly can be interpreted as a violation of SI; second, we discuss the effect of the mask on the PCL estimates of the APS, including how the orientation of the multipole plane with respect to the Galactic cut affects the retrieved multipole power from a masked sky.

\begin{figure*}
    \centering
    \begin{minipage}[b]{0.9\textwidth}
        \centering        \includegraphics[width=\textwidth]{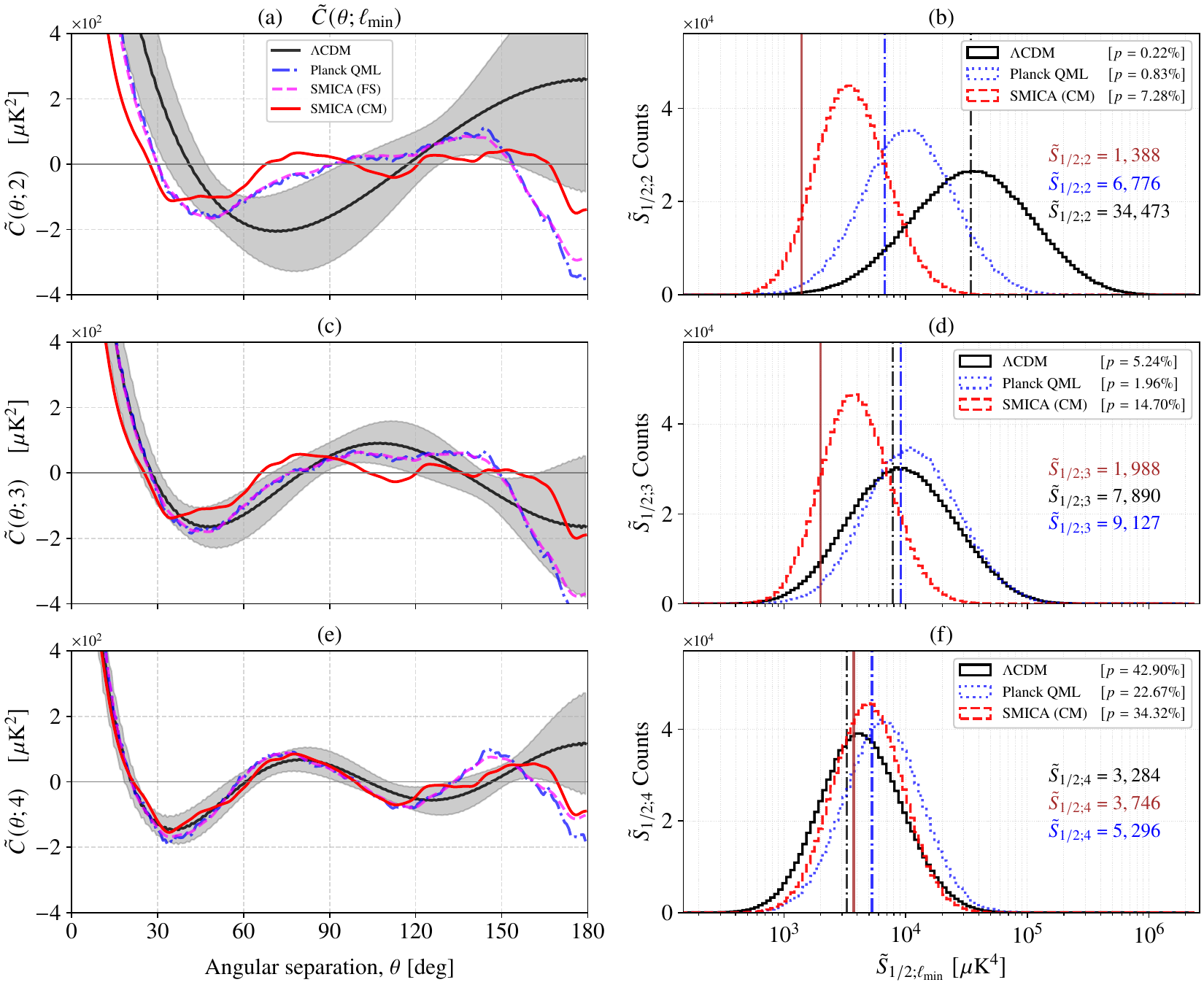}
    \end{minipage}

    \caption{ CMB angular correlation function and their corresponding \shalf{1/2} values (vertical lines) and distributions from $10^6$ full-sky maps.
    \textbf{Left}: \emph{Truncated} Angular correlation function, \truncc{\ell_{\min}} : 
    (a) 2pcf without the monopole and dipole, \truncc{2}; 
    (c) with the quadrupole removed as well, \truncc{3}; 
    (e) with the octopole removed, \truncc{4}. 
    The cut-sky SMICA $\hat C(\theta)$ (red) is anomalously low at $\theta \gtrsim 60^\circ$, unlike the fiducial \lcdm $\mathcal{C}(\theta)$ (black, with $1\sigma$ cosmic variance band) in (a). $\hat C(\theta)$ from Planck QML (dot-dashed blue) and SMICA full-sky PCL (dashed magenta) are also plotted; both are nearly identical and not as anomalously close to zero at large $\theta$ as the cut-sky correlation. On removing the quadrupole (c) and the octopole (e), the \lcdm curve moves closer to zero and closer to the observed cut-sky $C(\theta)$.   
    \textbf{Right}: \emph{Truncated} \truncs{1/2}{\ell_{\min}} distributions for the corresponding underlying APS:     (b) \truncs{1/2}{2}, (d) \truncs{1/2}{3}, (f) \truncs{1/2}{4}. The brown solid line indicates the observed cut-sky SMICA truncated \shalf{1/2} value; $p$-values are quoted for all \shalf{1/2} distributions corresponding to this. On removing the quadrupole and octopole, the \shalf{1/2} values and distributions for all underlying power spectra overlap.}
    \label{fig:S_half_tilde}    
\end{figure*}

The angular correlation measured from the cut-sky CMB maps, with non-optimal estimators such as the equivalent \texttt{PolSpice} or \texttt{NaMaster}-corrected pseudo-$C_\ell$, is anomalously close to zero at large angles (\figref{fig:S_half_tilde}a). As CHSS09 notes, the peculiarity of the inferred angular correlation function, \(C(\theta)\), is not that it differs from the theoretical expectation for \(\theta \gtrsim 60^\circ\), but that it remains close to zero. 

The anomaly is quantified by the \shalf{1/2} statistic of \eqnref{eq:S_mu}, computed from each $C(\theta)$ curve; the values are given in \tabref{tab:S_half_tilde}. The \shalf{1/2} of the cut-sky SMICA pseudo-$C_\ell$ is lower by factors of $4.2$ relative to the full-sky estimate, $4.9$ relative to Planck's QML estimate, and about $25$ relative to the fiducial \lcdm expectation. Its significance is conventionally expressed as a one-tailed $p$-value: the fraction of an ensemble of simulated \shalf{1/2} values that lie below the observed value. Among $10^6$ SI power spectrum realisations for the fiducial \lcdm model, generated as described in \secref{sec:datasets}, only $0.2\%$ have a lower \shalf{1/2} than the observed cut-sky value (\figref{fig:S_half_tilde}b), which corresponds to a $2.9\sigma$ anomaly.

\begin{table*} 
\centering
\caption{Comparison of the lowest multipole band powers $D_\ell = \ell(\ell+1)C_\ell/2\pi$ [in $\mu \rm K^2$], and the \emph{truncated} $\tilde{S}_{1/2}$ values [in $\mu \rm K^4$] for the different CMB angular power spectra.}
\label{tab:S_half_tilde}
\renewcommand{\arraystretch}{1.3}
\begin{tabular}{lcccccc}
\hline
APS 
& $\frac{3}{\pi}C_2$
& $\frac{6}{\pi}C_3$
& $\frac{10}{\pi}C_4$
& \shalf{1/2} 
& $\tilde{S}_{1/2,3}$
& $\tilde{S}_{1/2,4}$ \\
\hline
 \lcdm
& 1,016.0
& 962.6
& 911.3
& 34,473
& 7,890
& 3,284\\

Planck PR3 QML
& 225.9
& 936.9
& 692.2
& 6,776
& 9,127
& 5,296\\

SMICA Full-sky PCL
& 201.0
& 920.6 
& 717.2
& 5,871
& 8,169
& 4,814\\

SMICA Com-mask PCL
& \fcolorbox{red}{white}{121.3}
& \fcolorbox{red}{white}{344.8}
& 721.8
& \fcolorbox{dark_brown}{white}{1,388}
& 1,988
& 3,746\\

\emph{Chimera} APS
& 121.3
& 344.8 
& 911.3
& 719
& 1,369
& 3,284\\
\hline
\end{tabular}
\end{table*}

The $p$-value assumes the fiducial \lcdm power spectrum as the underlying APS.
To investigate whether the features driving the low \shalf{1/2} are intrinsic to the shape of the APS, we repeat our analysis with two alternative spectra: the Planck QML and the cut-sky SMICA PCL, for which the $ p$-values rise to $0.9\%$ ($2.4\sigma$) and $7.3\%$ ($1.5\sigma$), respectively (\figref{fig:S_half_tilde}b). 
These spectra are not physically motivated models, but the marked rise in $p$-values shows that a low \shalf{1/2}, in principle, is attainable from a statistically isotropic non-\lcdm model. Note that in the distributions of \shalf{1/2}, the mode of the distribution is not equal to the \shalf{1/2} value obtained from the underlying $\mathcal{C}(\theta)$. This mismatch is due to the bias in the estimator \shalf{1/2}, arising from its non-linear dependence on ${C}(\theta)$ (\appref{app:shalf_mask}).

\subsection{\texorpdfstring{\shalf{1/2}}{S-half} and the low quadrupole and octopole power}\label{sec:QO_depend}

It has been noted that the observed quadrupole is the only multipole whose variance, $\hat{C}_2$, is lower than its \lcdm expectation (at the few to 10 per cent level) from all measurements: from the cut sky with optimal or non-optimal estimators, and from foreground-cleaned or reconstructed full-sky maps (we find $p \approx 1.2\%$ for PCL and $4.7\%$ for QML value) \citep{2004MNRAS.348..885E, copi_no_2009, knight_low_2017}. Less attention has been paid to the octopole: $\hat{C}_3$ is close to the \lcdm expectation in full-sky foreground-cleaned maps and in the cut-sky QML estimate ($p = 55\%$), but the cut-sky PCL value is lowered by about $62\%$ ($p = 7.3\%$; \tabref{tab:S_half_tilde}). The cut-sky PCL estimate also yields the most significant \shalf{1/2} anomaly. It suppresses $\hat{C}_2$ as well, relative to its already low full-sky value, but to a lesser extent ($40\%$). Moreover, the joint $p$-value of the cut-sky PCL quadrupole and octopole power ($p = 0.1\%$) from \lcdm realisations is of the same order as that of the observed \shalf{1/2} anomaly ($p \approx 0.2\%$). Taking the look-elsewhere effect into account, the joint significance of the observed $\hat C_2^{(\rm CM)}$ and $\hat C_3^{(\rm CM)}$ would be reduced \citep{2004PhRvD..69f3516D}, but this correspondence nevertheless motivates investigating whether the low-\shalf{1/2} anomaly is related to the power in these multipoles.

A possible relation between them warrants a simple test: if the anomaly is carried by these two multipoles, it should disappear once they are removed. We therefore use the \emph{truncated} angular correlation function, \truncc{\ell_{\min}}, and the \emph{truncated} \truncs{1/2}{\ell_{\min}} statistic, computed from all multipoles $\geq \ell_{\min}$ (\eqnref{eq:S_mu_tilde}).
\citet{hajian_analysis_2007} first noted that once the quadrupole and octopole contributions are removed from the angular correlation function, the resultant $C(\theta)$ is no longer close to zero above $60^\circ$, and \citet{knight_low_2017} further showed that it instead lies close to the \lcdm expectation. 
In \figref{fig:S_half_tilde} we compare the regular correlation functions with their truncated counterparts. The observed SMICA cut-sky \truncc{3} is still close to zero, with \truncs{1/2}{3} increasing only by a factor of $1.4$, whereas once both the quadrupole and octopole are removed, \truncc{4} for masked SMICA follows the fiducial theory curve closely. The resulting \truncs{1/2}{4} even exceeds that of the fiducial \lcdm model (\tabref{tab:S_half_tilde}), with a $p$-value of about $43\%$ among \lcdm realisations, so \emph{the observed cut-sky \truncc{4} is not anomalous \citep{knight_low_2017}}.

The distributions of \truncs{1/2}{\ell_{\min}} for the different underlying APS show the same behavior (\figref{fig:S_half_tilde}). Removing the quadrupole lowers the \lcdm \truncs{1/2}{3} distribution so that it overlaps with the Planck QML one, because the QML spectrum, like the full-sky foreground-cleaned maps, has an anomalously low quadrupole and does not have small large-angle correlations once this is disregarded. When the octopole is also removed, the \truncs{1/2}{4} distributions for theory and masked SMICA overlap almost entirely, as do their observed values.\footnote{The $\ell=0,1$ contributions are already removed by convention, since they would otherwise dominate $C(\theta)$. Removing $\ell=2,3$ in the same way serves only to show the anomaly's dependence on specific multipoles.} The cut-sky SMICA \truncs{1/2}{4} increased by a factor of $2.7$ relative to \truncs{1/2}{2}, while the fiducial theory \shalf{1/2} dropped by a factor of $10.5$. It is observed that removing $\ell=2,3$ contributions introduces very little new correlation at $\theta > 60^\circ$ into the observed $\hat{C}(\theta)$. Instead, \emph{any} \lcdm CMB sky lacking a quadrupole and octopole is expected to have low correlations at large angles.

We quantify this possible relation between $C_2$, $C_3$ and \shalf{1/2}, using Spearman's rank correlation coefficient, $\rho $,  \citep{spearman1904proof}.\footnote{The Spearman correlation coefficient is given by
\(
    \rho = \frac{\mathrm{Cov}\left(\rm \mathbf{R}(X),  \mathbf{R}(Y)\right)}{\sigma_{{}_{\rm \mathbf{R}(X)}} \sigma_{{}_{\rm \mathbf{R}(Y)}}},
    \label{eq:spearman}
\)
where $\mathbf{R}(\rm X_i)$ denotes the rank of the $\rm X_i$ point and $\sigma_{{}_{\rm \mathbf{R}(X)}}$ is the standard deviation of the rank variables. } 
\citet{knight_low_2017} studied the correlation of \shalf{1/2} with $C_2$, while \citet{muir_covariance_2018} studied its correlation with both $C_2$ and $C_3$.
In an ensemble of $10^6$ SI \lcdm simulations, we observe that \shalf{1/2} is strongly correlated with the quadrupole power, with Spearman coefficient $\rho_{{}_2} = 0.92$, but only weakly with the octopole power, $\rho_{{}_3} \approx 0.17$ (\figref{fig:C2_C3_cov}). 
However, we find that the $C_\ell$--\shalf{1/2} correlation is poorly determined, and is sensitive to choice of the ensemble mean APS. The value $\rho_{{}_3} \approx 0.17$ holds for SI \lcdm maps with $\mathcal{C}_2 = 1063.9\,\mu\mathrm{K}^2$, but for $10^6$ Planck QML-derived maps, with $\mathcal{C}_2 = 236.5\,\mu\mathrm{K}^2$, it rises to $\rho_{{}_3} \approx 0.74$. The $C_3$--\shalf{1/2} correlation therefore depends on the assumed quadrupole power, and looking at the correlation of \shalf{1/2} with individual multipole power can therefore be misleading. 

\begin{figure}
    \centering
    \includegraphics[width=\linewidth]{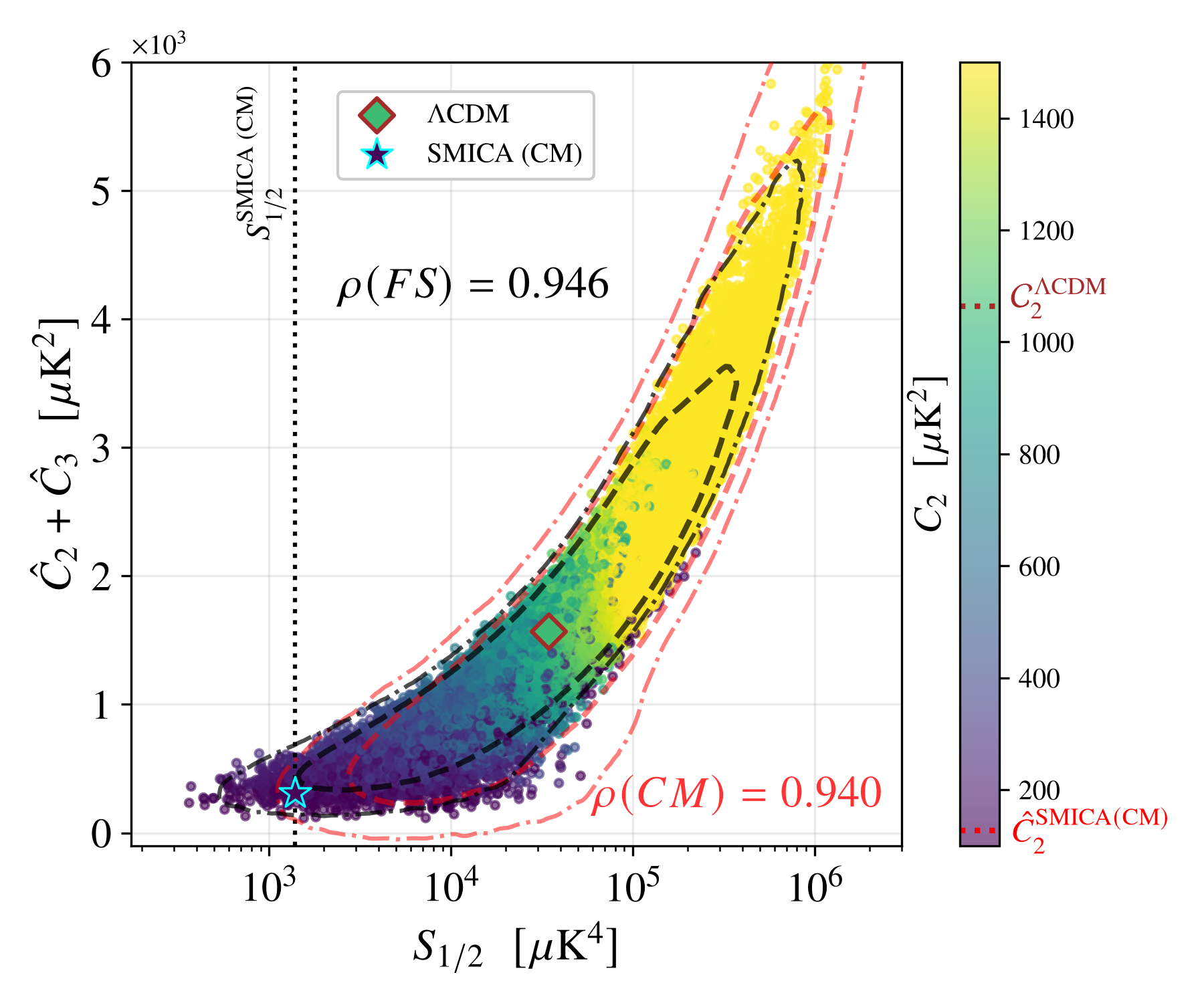}
    \caption{The combined $(\hat C_2+ \hat C_3)$--\shalf{1/2} distribution for the $10^6$ \lcdm power spectrum realisations, along with their $2\sigma$ (dashed) and $3\sigma$(dot-dashed) contours in black. The colour map is the realisation's $\hat C_2$ value. The brown diamond and the cyan star mark the \lcdm and cut-sky SMICA sum of multipole powers, respectively. The vertical black line indicates the cut-sky SMICA $S_{1/2} =1{,}388 \, \mu \rm K^4$. In red, we also have the $2\sigma$ and $3\sigma$ contours for an ensemble of $10^6$ cut-sky CMB simulations, with \shalf{1/2} calculated from pseudo-$C_\ell$s. The Spearman correlation coefficients are also given for both ensembles.} 
    \label{fig:C2_C3_shalf}
\end{figure}

Fixing $C_2$ to isolate the octopole dependence does not remove this problem, since the $C_3$--\shalf{1/2} coefficient still varies greatly with the chosen $C_2$. We therefore use the sum $C_2 + C_3$ instead. From the full-sky \lcdm maps we obtain the $(C_2+C_3)$--\shalf{1/2} distribution, shown in \figref{fig:C2_C3_shalf} with the $2\sigma$ and $3\sigma$ contours (along with the contours from $10^6$ masked \lcdm maps). The correlation coefficients are $\rho_{{}_{2+3}} \approx 0.95$ for the full-sky APS ensemble and $\rho_{{}_{2+3}} \approx 0.94$ for the masked maps, both higher than for $C_2$ alone. Thus \shalf{1/2} in \lcdm simulations is more strongly correlated with the \emph{sum} $C_2 + C_3$ than with either multipole individually, suggesting that \emph{simultaneously low values of both $C_2$ and $C_3$ are required to obtain a \shalf{1/2} as low as the observed value, in SI \lcdm realisations}.

\subsection{Dependence on the low multipoles}\label{sec:low_multipole_depend}

In this section, we explain the strong positive correlation observed between \shalf{1/2} and the lower multipoles analytically, by expanding the \shalf{1/2} matrix elements using Laplace's asymptotic formula for Legendre polynomials \citep{szego1939orthogonal}. 
Each term of \eqnref{eq:s_mu_quadratic}, denoted $\mathcal{S}_{\ell \ell'}(1/2)$, is proportional to $(2\ell+1)(2\ell'+1)\,C_{\ell}C_{\ell'}\,\mathscr{I}_{\ell \ell'}(1/2)$. The diagonal Legendre integrals scale as $\mathscr{I}_{\ell \ell}(1/2) \approx 4/[3(2\ell+1)] \propto \ell^{-1}$, while the off-diagonal ones are approximately
\begin{equation}
    \mathscr{I}_{\ell \ell'}(1/2) = \frac{-2}{\pi \sqrt{(2\ell+1)(2\ell'+1)} }\frac{\sin[(\ell-\ell')\pi/3]}{(\ell - \ell')} + \mathcal{O}\big( \ell^{-2} \big),
    \label{eq:Ill_approx}
\end{equation}
so that $\mathscr{I}_{\ell \ell'}(1/2) \propto \big[(\ell - \ell') \sqrt{\ell \ell'}\big]^{-1}$ (see \appref{app:Ill_approx} for the full derivation).

\begin{figure*} 
    \centering
    \includegraphics[width=0.7\linewidth]{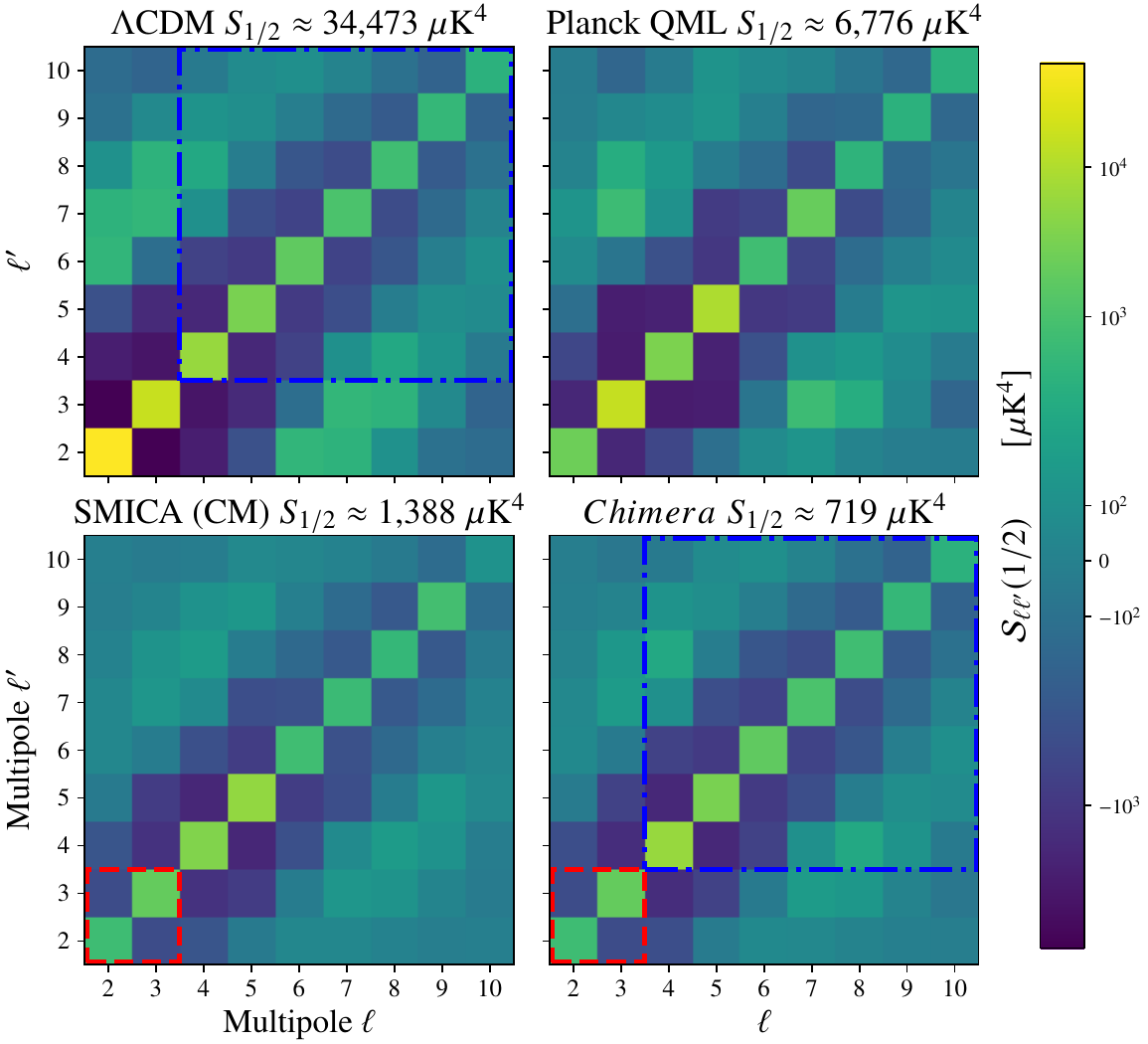}
    \caption{The \shalf{1/2} matrix ($\mathcal{S}_{\ell \ell'}(1/2)$) up to $\ell_{\rm max} = 10$, for fiducial \lcdm power spectrum, Planck PR3 QML power spectrum, cut-sky SMICA pseudo-$C_\ell$s and the \emph{Chimera} APS ( \lcdm APS but $C_2$ and $C_3$ are replaced with cut-sky SMICA values). The \shalf{1/2} value ($\ell_{\rm max}=100$) for each APS is also given atop each matrix. The red and blue boxes signify the composition of the \shalf{1/2} matrix for \emph{Chimera} APS, which is equal to cut-sky SMICA for $\ell = 2,3$ and \lcdm for $\ell \geq 4$.}
    \label{fig:s_half_matrix}
\end{figure*}

The $(\ell - \ell')^{-1}$ factor ensures that the diagonal and near-diagonal terms have the largest magnitude. The diagonal elements give the dominant \emph{positive} contribution to \shalf{1/2}, while the near-diagonal terms at $|\ell - \ell'| = 1, 2$ are negative and smaller in magnitude, and those at $|\ell - \ell'| = 3$ vanish. This sign pattern follows from the factor $\sin[(\ell-\ell')\pi/3]$ in \eqnref{eq:Ill_approx}, which also makes the $|\ell - \ell'| = 4, 5$ terms positive but small. \figref{fig:s_half_matrix} depicts the $\mathcal{S}_{\ell \ell'}(1/2)$ matrix up to $\ell_{\rm max} = 10$ for four power spectra: the fiducial \lcdm, the Planck PR3 QML, the cut-sky SMICA pseudo-$C_\ell$ and the \emph{Chimera} APS (described in \secref{sec:Chimera_APS}). For the \lcdm APS, the diagonal terms sum to $88\%$ of the total positive sum in the $\mathcal{S}_{\ell\ell'}$ matrix  ($82\%$, $79\%$ and $74\%$ for QML, SMICA PCL and \emph{Chimera}, respectively), the $|\ell - \ell'| = 1, 2$ terms sum to $-55\%$ ($88\%$ of all negative terms), and all remaining terms sum to $4.5\%$. 

Moreover, since $C_\ell \propto \ell^{-2}$, approximately for the low multipoles in the Sachs--Wolfe plateau, the matrix elements scale as $\mathcal{S}_{\ell \ell'}(1/2) \propto (\ell \ell')^{-3/2} (\ell - \ell')^{-1}$ off the diagonal and $\mathcal{S}_{\ell \ell}(1/2) \propto \ell^{-3}$ on it. The $\ell^{-3}$ scaling indicates that the lowest multipoles are the main contributors to \shalf{1/2} and hence to the correlation at $\theta > 60^\circ$. 

If $C_2$ is the largest entry in the power spectrum, the positive auto-correlation term $\mathcal{S}_{22}$ sets the scale of \shalf{1/2}, as seen for the fiducial \lcdm model, $\mathcal{S}_{22} \approx 5 \times 10^4 \; \mu \rm K^4$ ($54\%$ of the total positive contribution). If instead the octopole carries more power, $C_3 > C_2$, then $\mathcal{S}_{33} \propto (C_3)^2$ becomes the main source of non-vanishing correlation, as in the Planck QML APS, $\mathcal{S}_{33} \approx 1.5 \times 10^4 \; \mu \rm K^4$ ($33\%$). When $C_2$ and $C_3$ are both suppressed, $C_4$ (or $C_5$) supplies the largest contribution through $\mathcal{S}_{\ell \ell} \propto (C_\ell)^2$, a term smaller than what a \lcdm-like $C_2$ or $C_3$ would give. This is the configuration found in the PCL spectra of the observed cut-sky CMB, where $C_5$ is the dominant term with  $\mathcal{S}_{55} \approx 5.2 \times 10^3 \; \mu \rm K^4$ ($26\%$) and in the \emph{Chimera} APS, where  $\mathcal{S}_{44} \approx 5.9 \times 10^3 \; \mu \rm K^4$ ($23\%$). Hence, \emph{the multipole with the highest amplitude ($C_\ell$) in the power spectrum sets the scale of \shalf{1/2}}; more importantly, this dependence arises naturally from the Sachs--Wolfe scaling and the integral containing the Legendre polynomials rather than the statistical properties of the estimated two-point function.

\subsection{Minimisation of \texorpdfstring{\shalf{1/2}}{S-half}}\label{sec:minimise}
In this section, we develop an analytic formalism for minimising \shalf{1/2} over a set of $C_\ell$ to further probe the dependence of \shalf{1/2} on low multipoles. This is motivated by the discrepancy noted by CHSS09: they minimised \shalf{1/2} over the low-$\ell$ $C_\ell$ and observed that obtaining \shalf{1/2} lower than the cut-sky value requires tuning the full-sky APS up to $\ell = 5$. They concluded that the observed lack of correlation anomaly relies on unexpected cancellations between the $\ell \leq 5$ and higher-multipole contributions, implying that the observed $C_\ell$ are not independent and that the cut-sky CMB is not SI. They also noted another discrepancy: tuning $2 \leq \ell \leq 8$ reduced $S_{1/2}$ below $ 1\,\mu\mathrm{K}^4$ for the theoretical \lcdm spectrum, two orders of magnitude lower than the minimum obtained by tuning the observed full-sky spectrum. Here we show that this behaviour is a feature of SI CMB realisations.

\paragraph*{One multipole:}
We start with a single active multipole, $\ell = \ell^*$, using the decomposition of \eqnref{eq:S_mu_Ck}. For $\mu = 1/2$, $S_{1/2}(C_{\ell^*}) = I_{\ell^*\ell^*}(1/2)\, C_{\ell^*}^2 + 2C_{\ell^*} \bar{V}_{\ell^*}(1/2) + \bar{S}_{1/2;\ell^*}$ is quadratic in the power of the active multipole, $C_{\ell^*}$. The auto-contribution and the independent term, $\bar{S}_{1/2;\ell^*}$, are positive, while the cross-contribution, through $\bar{V}_{\ell^*}(1/2)$, is negative, since it is dominated by the near-diagonal terms with $|\ell - \ell^*| = 1, 2$ (\secref{sec:low_multipole_depend}). It therefore partially cancels the other two contributions.

Owing to this quadratic form, \shalf{1/2} has a minimum with respect to a single active multipole,
\begin{equation}
    C_{\ell^*}^{{}^{\min}} = -\frac{\bar{V}_{\ell^*}}{I_{\ell^*\ell^*}}, \qquad
    S_{1/2}(C_{\ell^*}^{{}^{\min}}) = \bar{S}_{1/2;\ell^*} - \frac{\bar{V}_{\ell^*}^2}{I_{\ell^*\ell^*}},
    \label{eq:Smin_single}
\end{equation}
where the minimiser $C_{\ell^*}^{{}^{\min}}$ is positive and is set by the power in all the other multipoles through $\bar{V}_{\ell^*}$, and $S_{1/2}(C_{\ell^*}^{{}^{\min}})$ is the lowest value of \shalf{1/2} attainable by varying $C_{\ell^*}$ alone. Above $C_{\ell^*}^{{}^{\min}}$, \shalf{1/2} increases monotonically with $C_{\ell^*}$, so that arbitrarily large values of \shalf{1/2} can be obtained by increasing the power in any single multipole.

This is the case for the fiducial \lcdm APS, where $C_2 \gg C_2^{{}^{\min}}$ drives \shalf{1/2} to large values (\figref{fig:S_half_parabolas}). The other multipoles, including the octopole, have powers close to their respective minimisers, and so can only reduce \shalf{1/2} slightly while $C_2$ remains at its \lcdm value. A value of \shalf{1/2} as low as the observed one is therefore only attainable in realisations with a low $C_2$, which is relevant since the observed quadrupole power is significantly lower than the fiducial value in the concordance model. 

\paragraph*{Several active multipoles:}
We now minimise \shalf{1/2} over several active multipoles at once. Let $A$ be the set of active multipoles, whose powers $\mathbf{C}_A$ are allowed to vary, while all the inactive multipoles, $\ell \notin A$, are held fixed. As for a single active multipole, \shalf{1/2} splits into three terms,
\begin{equation}
    S_{1/2}(\mathbf{C}_A) = \mathbf{C}_A^{T}\, \mathbf{I}_A\, \mathbf{C}_A + 2\,\mathbf{C}_A^{T}\, \bar{\mathbf{V}}_A + \bar{S}_{1/2;A},
    \label{eq:S_half_active_multipoles}
\end{equation}
where $\mathbf{I}_A$ is the submatrix of $I_{\ell\ell'}(1/2)$ restricted to the active multipoles, $(\mathbf{I}_A)_{\alpha\beta} = I_{\alpha\beta}(1/2)$ for $\alpha,\beta \in A$. The vector $\bar{\mathbf{V}}_A$ carries the cross-coupling between the active and the inactive multipoles,
\begin{equation}
    \bar{V}_\alpha(1/2) = \sum_{\ell \notin A} I_{\alpha\ell}(1/2)\, C_\ell, \qquad \alpha \in A,
\end{equation}
and the independent term is the contribution of the inactive multipoles alone,
\begin{equation}
    \bar{S}_{1/2;A} = \sum_{\ell,\ell' \notin A} C_\ell\, I_{\ell\ell'}(1/2)\, C_{\ell'} .
\end{equation}
Setting the partial derivatives of \shalf{1/2} with respect to each active multipole's amplitude, $C_\alpha$, to zero gives the minimiser and the minimum value,
\begin{equation}
    \mathbf{C}_A^{{}^{\min}} = -\mathbf{I}_A^{-1}\, \bar{\mathbf{V}}_A, \qquad
    S_{1/2}(\mathbf{C}_A^{{}^{\min}}) = \bar {S}_{1/2; A} - \bar{\mathbf{V}}_A^{T}\, \mathbf{I}_A^{-1}\, \bar{\mathbf{V}}_A.
    \label{eq:Smu_min}
\end{equation}
This expression holds for any set of chosen active multipoles, and for any $\mu$ with $I_{\ell\ell'}(\mu)$ in place of $I_{\ell\ell'}(1/2)$. The quadratic form $\bar{\mathbf{V}}_A^{T}\, \mathbf{I}_A^{-1}\, \bar{\mathbf{V}}_A$ is the largest reduction in \shalf{1/2} obtainable by adjusting the active multipoles $\alpha$. Since $\mathbf{I}_A$ has off-diagonal terms, the minimising powers $C_\alpha^{{}^{\min}}$ depend on one another as well as on the inactive multipoles.

We minimise \shalf{1/2} over the first $\ell^*$ multipoles, i.e., the active multipoles are $2 \leq \alpha \leq \ell^*$. The cross-coupling is then $\bar{V}_\alpha(1/2) = \sum_{\ell > \ell^*} I_{\alpha \ell}(1/2)\, C_{\ell},$ and the contribution of the inactive multipoles is the \emph{truncated} statistic \truncs{1/2}{\ell_{\min}} of \eqnref{eq:S_mu_tilde} with $\ell_{\min} = \ell^*+1 $. For the \lcdm APS, the minimised \shalf{1/2} falls roughly exponentially with $\ell^*$,\footnote{It falls exponentially, before saturating to a particular value, determined by the chosen upper truncation limit $\ell_{\max}$.} whereas for the observed full-sky APS it decreases much more slowly: at $\ell^* = 8$ the \lcdm minimum is about $20$ times smaller than that of the observed CMB spectra. This is the discrepancy pointed out by CHSS09.

\begin{figure}
    \centering
    \includegraphics[width=\linewidth]{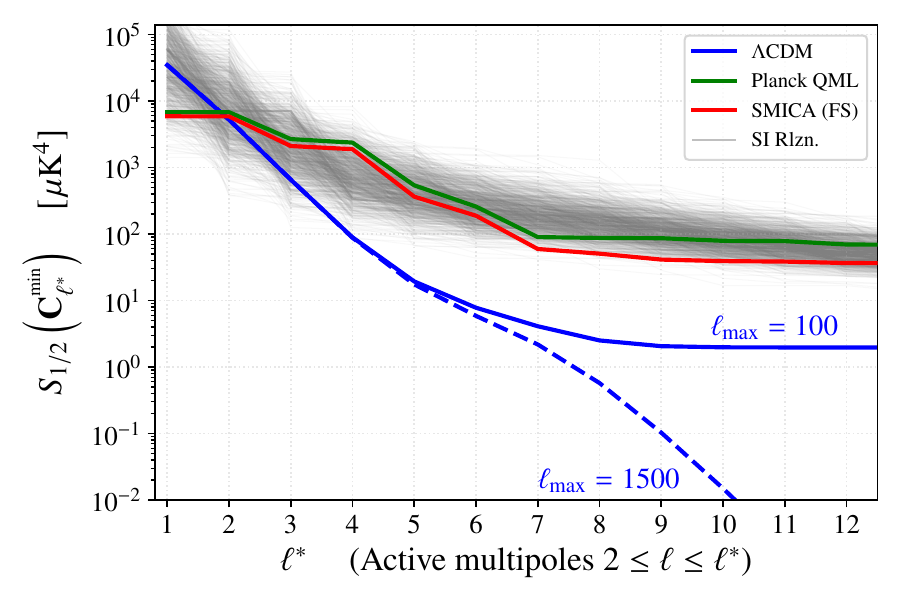}
    \caption{\shalf{1/2} minimised over the first $\ell^*$ multipoles, as a function of $\ell^*$, for the fiducial \lcdm APS (blue), the full-sky SMICA PCL (red) and the Planck QML APS (green). The gray curves show the same for the full-sky PCL of $10^3$ SI realisations of the \lcdm APS. $\ell^*=1$ represents no active multipoles. The solid lines use $\ell_{\max} = 100$ and saturate at a floor set by this upper truncation. For comparison, the dashed (blue) line uses $\ell_{\max}=1500$ for \lcdm APS and saturates to much smaller values.}
    \label{fig:S_half_min}
\end{figure}

The Planck QML power spectrum also shows this discrepancy; since the QML estimator assumes SI, the conclusion that CHSS09 reaches seems to be suspect. To test this, we minimise \shalf{1/2} for the full-sky PCL of $10^3$ SI \lcdm maps (\figref{fig:S_half_min}). These realisations do \emph{not} show an exponential decrease similar to the theoretical APS. We attribute the discrepancy to the theoretical spectra being smooth and monotonically decreasing at low $\ell$. Since higher-degree Legendre polynomials oscillate rapidly, the large-angle contributions of neighbouring multipoles with similar power cancel one another, so that the theoretical \shalf{1/2} can be minimised using only the first few multipoles. The power spectrum of a random realisation is not smooth; its higher-$\ell$ contributions do not cancel in this way, and they produce features on small angular scales which no adjustment of the lowest multipoles can remove. \emph{Since the discrepancy is present in all SI realisations, it is not an artefact of a violation of statistical isotropy in the observed CMB}.

\begin{figure}
    \centering
    \includegraphics[width=\linewidth]{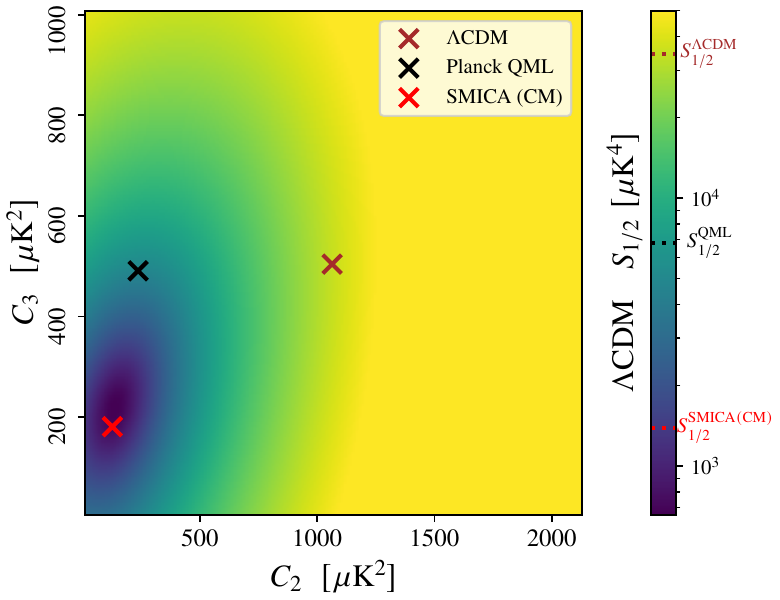}
    \caption{\shalf{1/2} as a function of the quadrupole and octopole power, $C_2$ and $C_3$, with all other multipoles fixed to the fiducial \lcdm APS. The brown, black and red crosses mark the \lcdm, Planck QML and cut-sky SMICA PCL values, respectively. Lowering the large-angle power ($C_2$ and $C_3$) lowers \shalf{1/2} and moves towards the valley of minimum values.}
    \label{fig:C2_vs_C3_heatmap}
\end{figure}

\paragraph*{The low-\texorpdfstring{\shalf{1/2}}{S-half} valley:}
The simplest case of \eqnref{eq:Smu_min}, with only the quadrupole and octopole active, $A = \{2, 3\}$, shows the joint dependence of \shalf{1/2} on $C_2$ and $C_3$ discussed above. In \figref{fig:C2_vs_C3_heatmap} we show \shalf{1/2} as a function of $C_2$ and $C_3$, with all other multipoles fixed to the fiducial \lcdm values. \shalf{1/2} has a valley at low $C_2$ and $C_3$, whose minimum is not at $(0,0)$ but at $(C_2, C_3)^{{}^{\min}} \approx (135.0,\,214.5)\,\mu\mathrm{K}^2$. The location of the valley illustrates that reducing the power (from the expected \lcdm value) in these multipoles reduces the correlation at large angles. This valley is not unique to the \lcdm power spectrum; in \figref{fig:C2_C3_heatmap}, we show the same heat map for the Planck PR3 QML and the cut-sky SMICA PCL spectra, along with $10^6$ \lcdm-derived full-sky amplitudes. The feature persists in all cases, and the minimisers for both APS lie close to the \lcdm one. This indicates that \emph{the reduced large-angle correlations or a low-\shalf{1/2} is, in effect, indistinguishable from a loss of power in the quadrupole and octopole}, contradicting the claims made in CHSS09 and \citet{2022JHEAp..34...49A}.

In \figref{fig:C2_vs_C3_heatmap}, it is interesting to note that the observed cut-sky $C_2$ and~$C_3$, $(127.0, 180.6)\,\mu\mathrm{K}^2$, lie close to the minimum of the valley. It can be reasoned that the observed quadrupole and octopole have assumed this power configuration to cancel the large-angle contributions of the other multipoles (CHSS09). As discussed in \secref{sec:QO_depend}, only the quadrupole is significantly lower than its \lcdm expectation in the observed CMB, while the octopole power is low only when measured on the masked sky with non-optimal estimators. The effect of the mask on these cut-sky amplitudes, therefore, needs to be accurately accounted for before interpreting the observed low \shalf{1/2} as a violation of SI.

\subsection{Is SI violation necessary for a low-\texorpdfstring{\shalf{1/2}}{S-half}?}\label{sec:SI_shalf}

\begin{figure*}
    \centering
    \includegraphics[width=\linewidth]{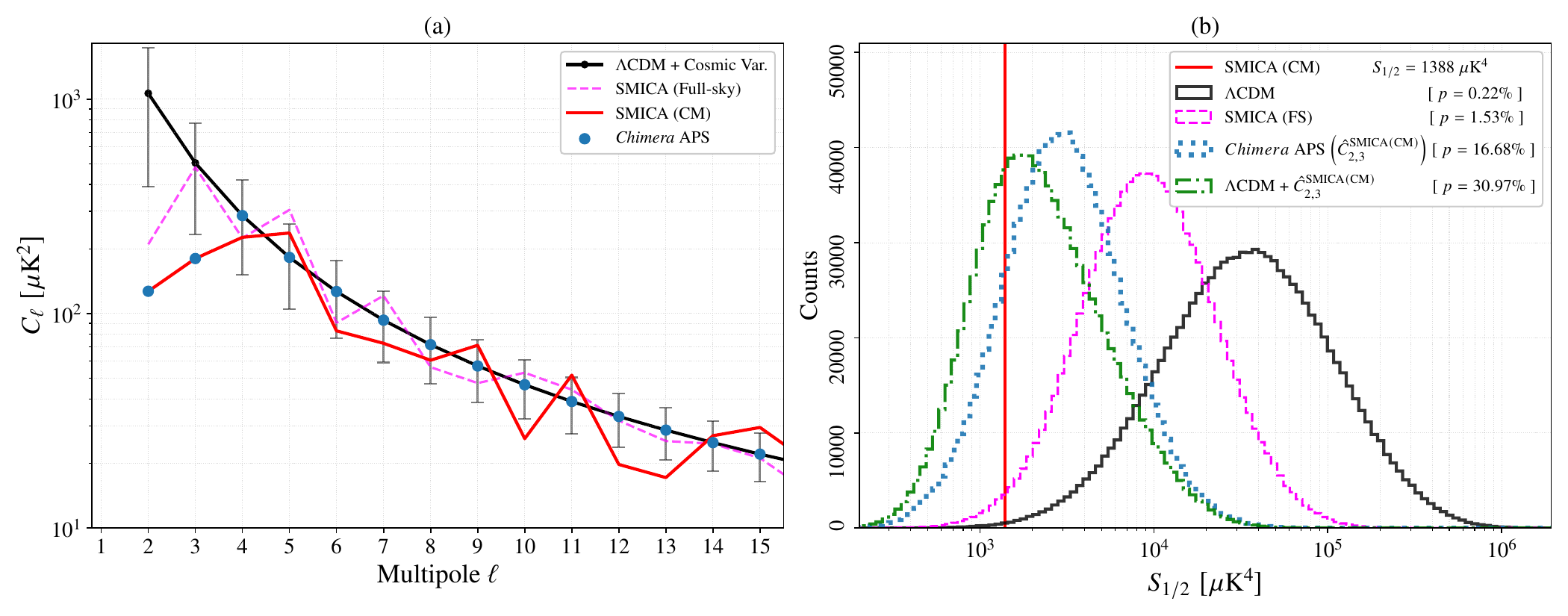}
    \caption{(a) Angular Power Spectra (APS) for the fiducial \lcdm model (black, with $1\sigma$ cosmic variance error bars), full-sky and cut-sky SMICA PCL (magenta and red), and the \emph{Chimera} APS (blue). Notice that \lcdm APS peaks at $\ell =2$, full-sky APS peaks at $\ell =3$, while cut-sky SMICA PCL peaks at $\ell = 5$. The largest power in the lowest multipoles sets the overall scale of the \shalf{1/2} value. (b) full-sky \shalf{1/2} distributions from an ensemble of $10^6$ maps generated from the \lcdm model (black), full-sky SMICA PCL (magenta), \emph{Chimera} APS (blue). We also plot a modified \lcdm \shalf{1/2} distribution in which the $C_2$ and $C_3$ are fixed for each realisation to the observed cut-sky (UT71) SMICA values (green). We note that the $p$-value for the observed \shalf{1/2} increases significantly from the \emph{Chimera} APS-derived distribution, $p \approx 16.7\%$, and from the fixed quadrupole-octopole power distribution, $p \approx 31\%$.}
    \label{fig:S_half_solved}
\end{figure*}

Having established, analytically and numerically, the dependence of the \shalf{1/2} statistic on the low multipole powers, especially the quadrupole and the octopole, we revisit the primary argument in the literature for SI violation based on the observed low-\shalf{1/2} \citep{copi_lack_2015, jones_strong_2026}. The argument is that the large-angle $C(\theta)$ contributions from $2 \leq \ell \leq 5$ are cancelled by those from $\ell \geq 6$, and that this requires specially chosen low-$\ell$ $C_\ell$. 
We test this by constructing a \emph{Chimera} power spectrum, with $C_2$ and $C_3$ of the \lcdm spectrum being replaced with the cut-sky SMICA pseudo-$C_\ell$ values; see \figref{fig:S_half_solved}a for the power spectra.\footnote{The idea of \emph{Chimera} APS is similar to the low-Q \lcdm model in \citet{2003MNRAS.346...47G}, which has $C_2 = 0$ and $C_3 = \tfrac{1}{2} \mathcal{C}_3^{\Lambda \rm CDM}$.} Its \shalf{1/2} is even lower than the cut-sky SMICA value (\tabref{tab:S_half_tilde}), and its $\mathcal{S}_{\ell\ell'}$ matrix combines the observed $\ell=2,3$ elements with the fiducial elements for $\ell \geq 4$ (\figref{fig:s_half_matrix}).

We already demonstrated that the off-diagonal cancellation terms in the $\mathcal{S}_{\ell \ell'}(1/2)$ matrix come from $\mathscr{I}_{\ell \ell'}$ and are present even for \lcdm APS. These negative terms are simply overshadowed by the large positive $\mathcal{S}_{22}$ and $\mathcal{S}_{33}$ terms for the theoretical model and become apparent for any lower value of $C_2$ and $C_3$, as in the case of a \emph{Chimera} spectrum (\figref{fig:C2_vs_C3_heatmap}). 
The simulations bear this out: for $10^6$ SI full-sky maps drawn from the \emph{Chimera} spectrum, the $p$-value of the observed cut-sky \shalf{1/2} rises from the \lcdm distribution's $p = 0.2\%$ to $16.8\%$ ($1\sigma$); see \figref{fig:S_half_solved}. The cut-sky pseudo-$C_\ell$ from the same maps gives a $p$-value of $6.8\%$ ($1.5\sigma$). This significant difference between the \emph{Chimera} APS-based cut-sky and full-sky \shalf{1/2} distributions illustrates an important point: masking the sky increases the variance of estimated $\hat C_\ell$, which biases the cut-sky $\hat S^{\rm (M)}_{1/2}$ to larger values; see \eqnref{eq:S_half_bias}. This reflects the inefficiency of the mask and pseudo-$C_\ell$ combination in recovering small full-sky \shalf{1/2} values, which we discuss further in \appref{app:shalf_mask}.

In addition to the \emph{Chimera} APS, we tried other modified power spectra obtained by optimising the \lcdm APS ($\ell_{\min}=4$ and $\ell^* = 5-20$) to minimise the underlying \shalf{1/2} without reducing power in the quadrupole and octopole. None reached \shalf{1/2} $< 25,000\,\mu\rm K^4$, as the \lcdm \shalf{1/2} is dominated by the large $C_2$ contribution (\secref{sec:low_multipole_depend}). Such models are not physically motivated, are inconsistent with the observed CMB spectra, and raise the $p$-value of the observed anomaly only to $p \lesssim 2.3\%$. Under SI, the bias of $\hat S_{1/2}$ is set by the cosmic variance of $C_2$ and $C_3$. For independent $C_\ell$, the only way to significantly reduce both terms in \eqnref{eq:S_half_bias} therefore appears to be to lower the quadrupole and octopole power below the \lcdm expectation.

We also test whether a joint suppression of power in the quadrupole and octopole can account for the lack of large-angle correlation in the observed sky. 
This is done by fixing the $C_2$ and $C_3$ of each \lcdm realisation to the observed cut-sky values; we get $p = 31\%$ ($0.5\sigma$). Thus, once the observed low quadrupole and octopole are accounted for, the lack of large-angle correlation is no longer anomalous with \lcdm. Fixing the observed $\hat C_{2,3}^{\rm (M)}$ into the cut-sky \lcdm simulations, the $p$-value increases to $\approx 6.9\%$ ($1.5\sigma$) as well; see \figref{fig:masked_S_half_dist}.
This, combined with our previous results, demonstrates that the observed lack of large-angle correlation anomaly is equivalent to the observed loss of power in the quadrupole and octopole.

Our results therefore explain the observations made by CHSS09. The cancellation between the contributions to $C(\theta)$ from different multipoles, encoded in the off-diagonal terms of $\mathcal{S}_{\ell\ell'}$, is present for the \lcdm spectrum and any reasonable APS. It does not require correlated $C_\ell$, and an SI \emph{Chimera} spectrum with only $C_2$ and $C_3$ lowered already reproduces a low $S_{1/2}$. \emph{Violation of SI is thus not necessary. What is necessary is a deficit of power at $\ell = 2, 3$, which links the observed lack of large-angle power (variance) to the lack of large-angle correlations}. Any model or systematic that explains the \shalf{1/2} anomaly under the assumption of a statistically isotropic CMB must therefore lower these multipoles relative to \lcdm. We will look at the galactic cut as a source of power suppression in \secref{sec:masks}. In the next section we examine whether violations of SI (off-diagonal terms in \eqnref{eq:alm_cov}) could alleviate the anomaly without requiring loss of power.

\subsection{Can SI violation produce low-\texorpdfstring{\shalf{1/2}}{S-half}?} \label{sec:nSI_shalf}

In the previous section, we showed that the low cut-sky \shalf{1/2} value can be accounted for within an SI universe by a reduction of power in the lowest two multipoles. In this section, we test the converse question: with an unmodified APS $\mathcal{C}_\ell$, how much can a loss of SI alone lower $\ensemble{\hat{S}_{1/2}}$ and raise the probability of observing a value as small as the cut-sky SMICA measurement?

We do so by optimising the covariance matrix $\mathbf{\Gamma}$ (\eqnref{eq:alm_cov}), to minimise $\ensemble{\hat{S}_{1/2}}$. \eqnref{eq:s12_expectation} shows that off-diagonal terms in the covariance matrix can only affect the bias term; thus a  model-independent lower bound on the expected value of \shalf{1/2} follows immediately by noting that 
$\operatorname{tr}\!\big[\mathbf{K}\,\mathbf{I}(1/2)\big] \geq 0$ or, equivalently, 
$ \operatorname{Var}[\hat C(\theta)] \geq 0  $ (\eqnref{eq:S_half_bias}). Therefore, at fixed mean power spectrum $\mathcal{C}_\ell$, nSI is not able to reduce $\ensemble{\hat{S}_{1/2}}$ below the deterministic mean-spectrum floor $S_{1/2}[\mathcal{C}(\theta)]$: $34{,}576\,\mu\mathrm{K}^4$ for \lcdm and $6{,}762\,\mu\mathrm{K}^4$ for Planck QML ($\ell_{\max} = 20$; see \tabref{tab:si_opt}), both are well above the cut-sky SMICA value of $1{,}336\,\mu\mathrm{K}^4$.

The expected value $\ensemble{\hat{S}_{1/2}}$ can nevertheless be lower than the SI expected value by introducing positive off-diagonal terms in the covariance matrix $(K_{\ell\ell'} > 0)$. We optimize these terms under the physical constraints defined in \secref{sec:method_si_opt}, which yields the bounds summarised in \tabref{tab:si_opt}:
\begin{itemize}
    \item \emph{SDP bound in $\bm{K}$:} Imposing the physical diagonal bounds on $K_{\ell\ell}$ (\eqnref{eq:diag_bounds}) gives a lower bound of $\ensemble{\hat{S}_{1/2}} = 42{,}746\,\mu\mathrm{K}^4$ for \lcdm APS (with a $69.6\%$ reduction in the bias term) and $6{,}858\,\mu\mathrm{K}^4$ for Planck QML APS (with a $98.8\%$ reduction).
    \item \emph{Physically realisable covariances $\mathbf{\Gamma}$:} We also optimise directly over valid harmonic covariances, which yields a tighter limit due to a finite number of modes ($2\ell+1$ per multipole) available to create the cross-multipole correlations without excessively inflating $K_{\ell\ell}$. For \lcdm APS, the optimal realisable $\mathbf{\Gamma}$ lowers $\ensemble{\hat{S}_{1/2}}$ from $61{,}413$ (SI) to $47{,}336\,\mu\mathrm{K}^4$. For Planck QML APS, the optimal covariance lowers $\ensemble{\hat{S}_{1/2}}$ from $15{,}010$ (SI) to $8{,}302\,\mu\mathrm{K}^4$. 
\end{itemize}

\begin{figure}
    \centering
    \includegraphics[width=\linewidth]{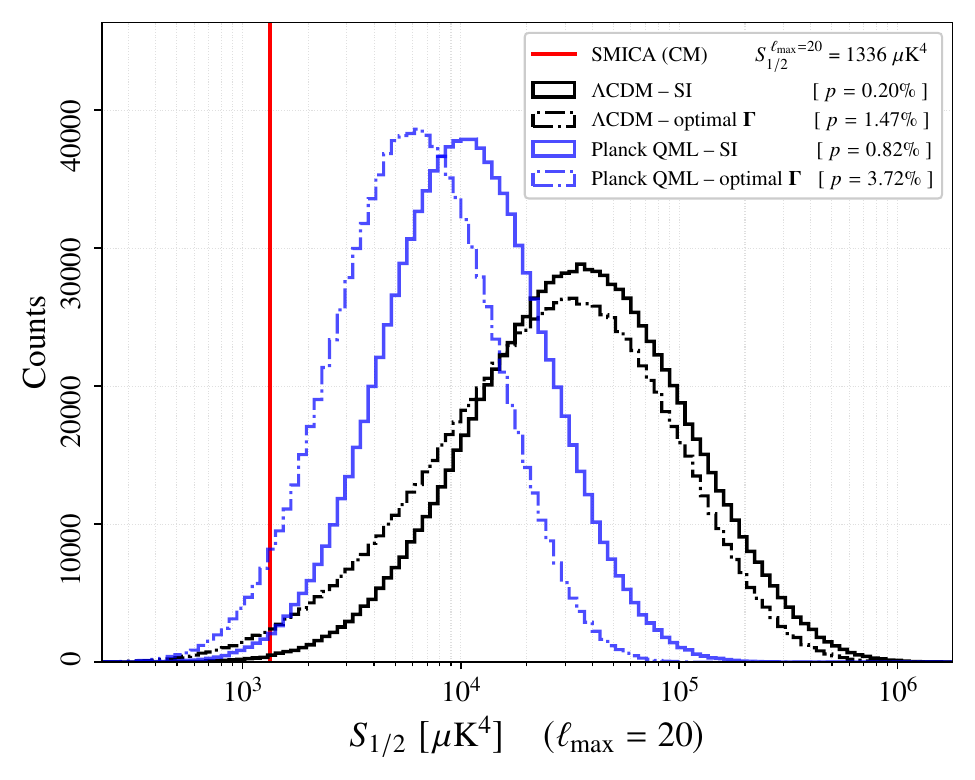}
    \caption{Distributions of $\hat{S}_{1/2}$ from $10^6$ realisations ($\ell_{\max}=20$) for the \lcdm (black) and Planck QML (blue) APS, comparing SI (solid) and the nSI that minimises the expected value of $\hat{S}_{1/2}$ (dashed). The vertical line indicates the cut-sky SMICA measurement ($1{,}336\,\mu\mathrm{K}^4$), with the corresponding $p$-values mentioned in the legend. }
    \label{fig:S12_nSI}
\end{figure}

To assess how likely the anomaly is under this optimised nSI model, we compute $10^6$ full-sky realisations from the harmonic covariance matrix $\mathbf{\Gamma}$ that minimises the expected value of $\hat{S}_{1/2}$, while still being realisable. We show the $p$-value for these nSI ensembles compared to the SI case in \tabref{tab:si_opt}, and the distributions in \figref{fig:S12_nSI}. Masking the simulations would increase the variance bias and lower the resulting $p$-values, as explained in \appref{app:shalf_mask}. We note that the optimal covariance matrix is the one that minimises the expected value of $\hat{S}_{1/2}$, not the one that maximises the $p$-value.  

For the \lcdm APS, the optimal $\mathbf{\Gamma}$ modestly shifts the $\hat{S}_{1/2}$ distribution toward lower values (\figref{fig:S12_nSI}), increasing the $p$-value from $0.2\%$ ($2.9\sigma$) under SI to $1.47\%$ ($2.2\sigma$). Even with this optimal Gaussian loss of SI, which presents extreme correlations between different $a_{\ell m}$, the cut-sky anomaly is only mildly affected and remains above $2\sigma$, an effect much smaller than the $p \approx 16\%$ obtained in \secref{sec:SI_shalf} by only suppressing $C_2$ and $C_3$ within an SI universe. Importantly, the effect of any nSI model is limited by the fact that the mean of the distribution cannot be lower than the mean spectrum floor $S_{1/2}[\mathcal{C}(\theta)]$ and, in practice, it must be larger than it, even with large $C_\ell$-$C_{\ell'}$ correlations.

\begin{table}
\centering
\caption{Expected $\ensemble{\hat{S}_{1/2}}$ (in $\mu\mathrm{K}^4$) and one-tailed $p$-values for the cut-sky SMICA value ($1{,}336\,\mu\mathrm{K}^4$, computed numerically with $10^6$ full-sky realisations at $\ell_{\max}=20$) under both SI and optimal nSI at fixed APS.}
\label{tab:si_opt}
\renewcommand{\arraystretch}{1.3}
\resizebox{\columnwidth}{!}{%
\begin{tabular}{lcccc}
\hline
& \multicolumn{2}{c}{\lcdm} & \multicolumn{2}{c}{Planck QML} \\
Model / Bound & $\ensemble{\hat{S}_{1/2}}$ & $p_{{}_{\rm UT71}}$ & $\ensemble{\hat{S}_{1/2}}$ & $p_{{}_{\rm UT71}}$ \\
\hline
Mean floor: $S_{1/2}[\mathcal{C}(\theta)]$ & $34{,}576$ & --- & $6{,}762$ & --- \\
Statistically isotropic (SI) & $61{,}413$ & $0.20\%$ & $15{,}010$ & $0.82\%$ \\
SDP bounds in $\bm{K}$ & $42{,}746$ & --- & $6{,}858$ & --- \\
Realisable $\mathbf{\Gamma}$ & $47{,}336$ & $1.47\%$ & $8{,}302$ & $3.72\%$ \\
\hline
\end{tabular}}
\end{table}

Together, \figref{fig:S12_nSI} and \tabref{tab:si_opt} complement the conclusions of \secref{sec:SI_shalf}. Physically possible Gaussian violations of SI at a given \lcdm APS reduce $\ensemble{\hat{S}_{1/2}}$ by a small amount, keeping the significance of the \shalf{1/2} anomaly above $2\sigma$ ($p \approx 1.5\%$). Although the $p$-value is indeed increased by a factor of $7$, recovering a typical $p$-value would still require suppressing the low-$\ell$ APS. A combined model with a modification of the APS and nSI effects cannot be ruled out. Since the \shalf{1/2} statistic responds weakly to nSI, it is a poor discriminator between SI and nSI universes.
In the next section (\secref{sec:masks}), we examine the possible role of the Galactic mask in suppressing the recovered low-multipole power.

\subsection{Effect of the mask on APS estimators}  
\label{sec:masks}

In  \secref{sec:QO_depend}, we noted that the octopole power on the cut-sky CMB is considerably reduced when measured with non-optimal estimators, compared to its full-sky or cut-sky QML amplitude. It is not obvious whether estimators that are unbiased in the ensemble-average sense should return suppressed values of $\hat{C}_2$ and $\hat{C}_3$ from a cut sky, or whether this is a special property of the observed sky. In this section, we show that the pseudo-$C_\ell$ estimator and other equivalent non-optimal estimators are biased when recovering low-$\ell$ amplitudes, with the bias depending on the shape and orientation of the multipole planes relative to the Galactic cut. The values $\hat{C}_2^{(\rm M)}$ and $\hat{C}_3^{(\rm M)}$ measured on the observed cut-sky maps are therefore suppressed relative to the underlying full-sky power, and should not be taken at face value as measurements of the true low-$\ell$ amplitudes.

\paragraph*{Size of the mask:} Previous studies have debated the role of Galactic masking and cut-sky estimators in the low-\shalf{1/2} anomaly, with larger masks generally yielding lower \shalf{1/2} values and recent minimally masked maps showing reduced significance of the anomaly \citep{efstathiou_large-angle_2010, copi_large-angle_2010, copi_lack_2015, gruppuso_two-point_2014,  herold_nearly_2026}. 
Motivated by these works, we examined how mask resolution and the accompanying reduction of available sky fraction (\secref{sec:datasets}) affect the recovered low-multipole power and \shalf{1/2} using the Planck PR3 SMICA map and the Planck common mask downgraded to different $N_{\rm side}$ values. At each resolution, we apply the corresponding mask and compute the cut-sky PCL power spectrum. \tabref{tab:nside_summary} lists the recovered quadrupole and octopole amplitudes, $\hat{C}_2^{(\rm M)}$ and $\hat{C}_3^{(\rm M)}$, together with the resulting \shalf{1/2}. As the available sky fraction decreases, the recovered quadrupole and octopole amplitudes are increasingly suppressed, accompanied by a decrease in \shalf{1/2}.\footnote{The increase in the \shalf{1/2} value at $N_{\rm side} = 64$ is likely an artefact of beam deconvolution due to coarse pixelization of the sky at lower resolutions.} The trend is even stronger when the spectra are not beam-deconvolved (not included in this work). Thus, the same map with progressively coarser masks yields increasingly pronounced suppression of the lowest multipoles and a stronger lack of large-angle correlations anomaly.

\begin{table*}
    \centering
    \caption{Summary of the masks at each resolution: $N_{\rm side}$, sky fraction retained by the common mask (CM), with measured cut-sky SMICA pseudo-$C_{2,3}$ and the corresponding \shalf{1/2} values calculated with $\ell_{\max} = 100$. We also include the sky fraction outside the Galactic cut (GC). The first row denotes the SMICA full-sky PCL values and \shalf{1/2} at $N_{\rm side} = 2048$. As $f_{\rm sky}^{\rm (CM)}$ decreases so does the recovered $\hat C_{2,3}^{\rm (M)}$ and the \shalf{1/2}.}
    \label{tab:nside_summary}
    \renewcommand{\arraystretch}{1.3}
    \begin{tabular}{cccccc}
        \hline
        $N_{\rm side}$ & $f_{\rm sky}^{\rm (CM)}$ ($\%$) & $f_{\rm sky}^{\rm (GC)}$  ($\%$) & $\frac{3}{\pi}\hat C_2 \; [\mu \rm K^2]$ & $\frac{6}{\pi}\hat C_3 \; [\mu \rm K^2]$ & \shalf{1/2}\; [$\mu \rm K^4$] \\
        \hline      
        2048 & 100 & 100 & 201.0 & 920.6 & 5,871 \\
        2048 & 77.9 & 79.8 & 134.4 & 467.5 & 1,374 \\
        512  & 75.5 & 78.8 & 132.4 & 440.9 & 1,334 \\
        256  & 74.7 & 78.0 & 131.0 & 420.1 & 1,322 \\
        128  & 73.6 & 76.3 & 128.6 & 389.9 & 1,310 \\
        64   & 71.3 & 73.8 & 121.3 & 344.8 & 1{,}388 \\
        32   & 68.8 & 69.9 & 111.1 & 283.1 & --- \\
        16   & 64.5 & 65.1 & 113.2 & 238.53 & --- \\
        \hline
    \end{tabular}
\end{table*}

\paragraph*{Orientation of the multipole:} 
 We now investigate whether the suppression seen in the observed quadrupole and octopole is special to the observed CMB sky, or a general consequence of the cut-sky estimator that would affect all realisations. This follows from the orientation-dependent explanation proposed by \citet{pontzen_cut-sky_2010}: the observed quadrupole and octopole concentrate power near the Galactic plane, so masking this region disproportionately removes their power and suppresses $C(\theta)$. They also showed that for $f_{\rm sky}\lesssim 65\%$, both optimal and non-optimal estimators recover suppressed $C_2$ and $C_3$, albeit to different degrees.  We also specifically test whether the suppression of recovered power for a given multipole is related to how close that multipole's plane lies to the applied Galactic cut. 

We define, for the $\ell^{\rm th}$ multipole, the axis $\hat{\mathbf n}_\ell$ about which the angular momentum dispersion (AMD) of that multipole is given by
\begin{equation}
    \langle {\Delta T (\uvec {n}_\ell) \big| (\uvec {n}_\ell \cdot \mathbf{L})^2 \big| \Delta T (\uvec {n}_\ell)}\rangle = \sum_{m=-\ell}^{\ell} m^2\, \big|a_{\ell m}(\uvec {n}_\ell)\big|^2 ,
    \label{eq:AMD}
\end{equation}
is maximized \citep{2004PhRvD..69f3516D}. We define the \emph{multipole plane} as the plane normal to $\hat{\mathbf n}_\ell$. A multipole can also be represented by $\ell$ Maxwell multipole vectors and an overall amplitude \citep{copi_multipole_2004}. For lower multipoles, the normal to the plane defined by these vectors closely aligns with the AMD axis, providing equivalent descriptions of the multipole plane. 

\begin{figure}
    \centering
    \includegraphics[width=\linewidth]{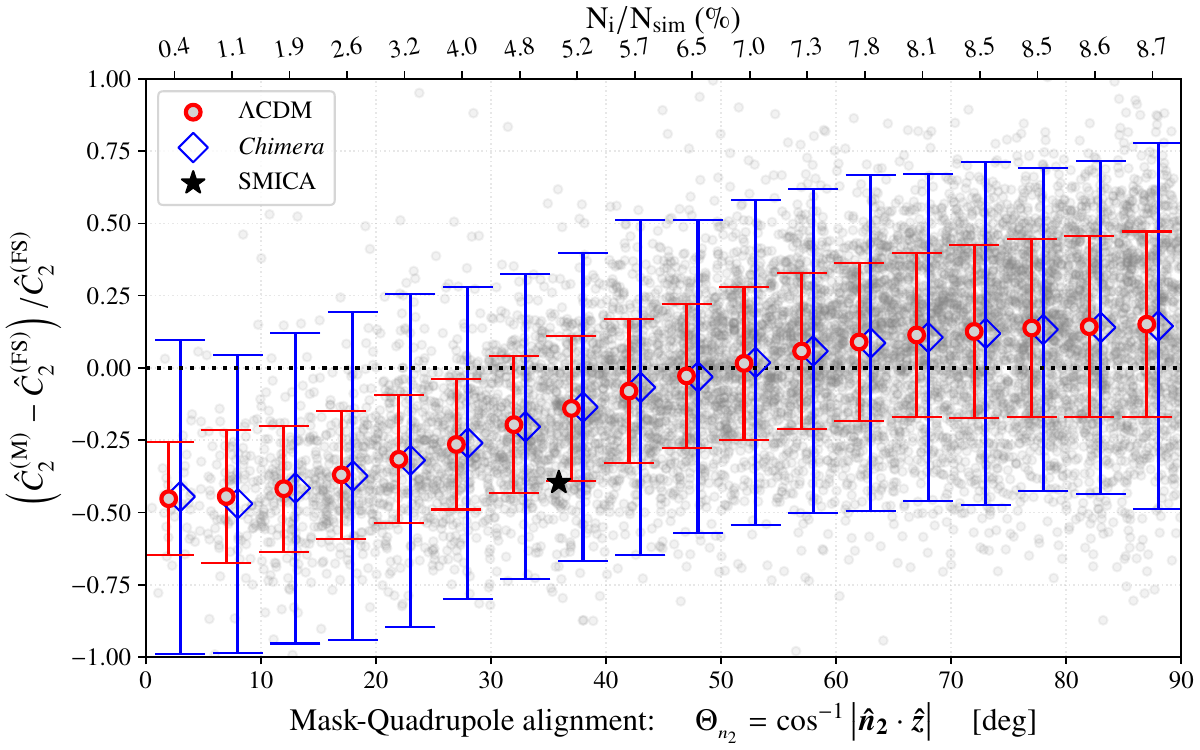}
    \caption{Fractional change in the quadrupole power due to masking, $(\hat C_2^{(\rm M)}-\hat C_2^{(\rm FS)})/\hat C_2^{(\rm FS)}$, as a function of the quadrupole--mask alignment angle $(\Theta_{\uvec{n}_2})$ for $10^5$ SI \lcdm simulations (gray points). Red circles show the mean in $5^\circ$ bins, with error bars indicating the $1\sigma$ scatter; blue diamonds show the corresponding results for \emph{Chimera} simulations with $\mathcal{C}_2=\hat C_2^{\rm SMICA(FS)}$. The cut-sky PCL estimator suppresses quadrupole power when the quadrupole plane lies close to the Galactic cut ($\Theta_{\uvec{n}_2}\lesssim40^\circ$) and overestimates it at larger angles ($\Theta_{\uvec{n}_2}\gtrsim50^\circ$). The black star marks the observed SMICA map, and the observed suppression lies within the $1\sigma$ scatter of the \emph{Chimera} simulations. The top axis gives the fraction of simulated maps that lie in that $\Theta$-bin. Although the estimator remains unbiased when averaged over all orientations, its realisation-dependent bias correlates with the quadrupole--mask alignment.}
    \label{fig:C2_orientation}
\end{figure}

We simulate an ensemble of $10^5$ SI maps from the fiducial \lcdm model at $N_{\rm side}=64$. For each map, we determine the AMD-maximizing axis $\uvec{n}_\ell$ of the first ten multipoles and compute the angle $\Theta_{\uvec{n}_\ell}$ between the multipole plane and the Galactic cut through $\cos\Theta_{\uvec{n}_\ell} = \big|\uvec{n}_\ell \cdot \uvec{z}\big|$.\footnote{The Galactic cut lies along the $XY$-plane in Galactic coordinates, with $\uvec{z}$ its normal.} We compute the full-sky and cut-sky PCL spectra, using the Planck Common mask. \figref{fig:C2_orientation} shows the fractional change in the cut-sky quadrupole power against $\Theta_{\uvec{n}_2}$, averaged in $5^\circ$ bins. When the quadrupole plane lies close to the Galactic cut ($\Theta_{\uvec{n}_2} < 40^\circ$), on average the recovered $\hat{C}_2^{(\rm M)}$ is \emph{suppressed} by up to $45\%$ of the full-sky quadrupole power; for $\Theta_{\uvec{n}_2} > 50^\circ$, it is \emph{overestimated} by up to $15\%$. Thus, the estimator bias depends on the orientation of the multipole plane relative to the galactic mask. We repeat the analysis using \emph{Chimera} APS-derived maps with $\mathcal{C}_2 = \hat{C}_2^{\rm SMICA(FS)}$. These simulated maps exhibit the same orientation-dependent bias as the \lcdm simulations, but with much larger $1\sigma$ error bars (\figref{fig:C2_orientation}). The suppression measured in the cut-sky SMICA quadrupole lies comfortably within the $1\sigma$ band. Note that although about $64\%$ of all SI maps have $\Theta_{\uvec{n}_2} > 50^\circ$, only half of the maps overestimate $\hat C_2$, and averaged over all alignment angles the pseudo-$C_\ell$ estimator remains unbiased.

\begin{figure}
    \centering
    \includegraphics[width=\linewidth]{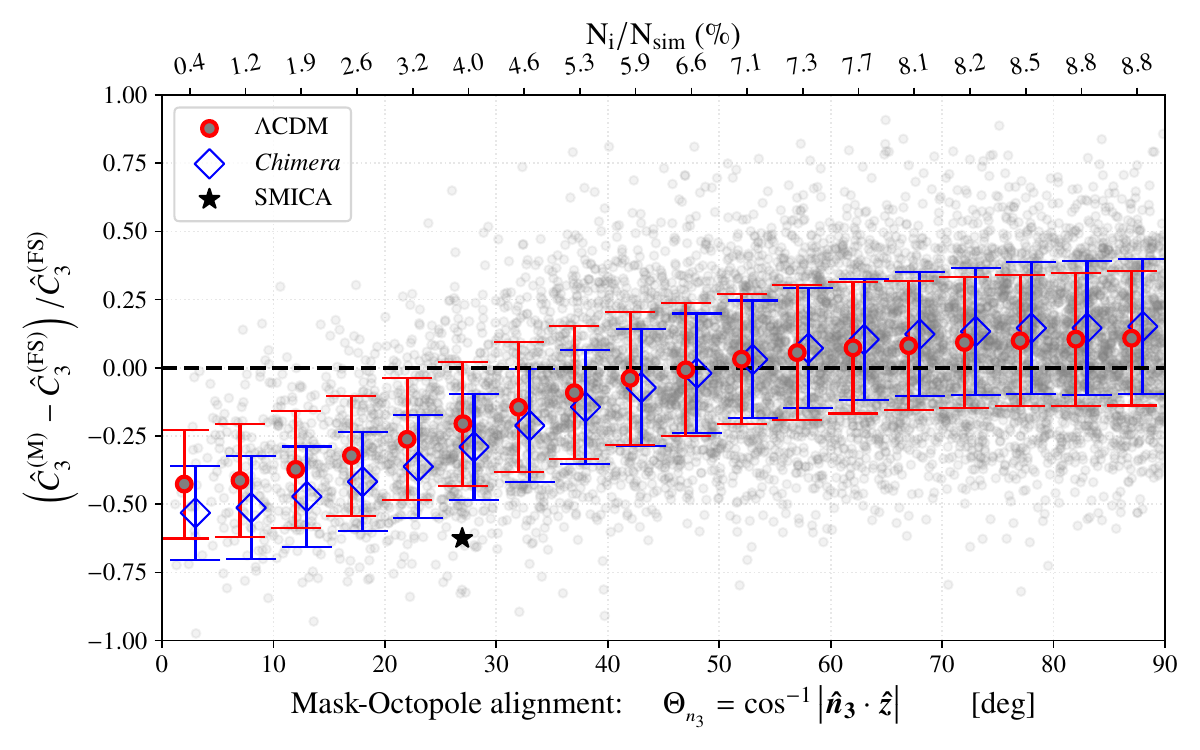}
    \caption{Similar to \figref{fig:C2_orientation}: fractional change in the octopole power from masking as a function of the octopole-mask alignment angle $(\Theta_{\uvec{n}_3})$ for $10^5$ SI \lcdm simulations (gray points) with their $ 5^\circ$-binned average (red circles). The simulated \emph{Chimera} maps with a planar octopole (like in the observed full-sky CMB) and a lower $\mathcal{C}_2$ show a slightly stronger bias (blue diamonds). The observed suppression in the SMICA map lies $1.7\sigma$ away from the \emph{Chimera} simulations mean. }
    \label{fig:C3_orientation}
\end{figure}

The fractional change in the octopole against the mask--octopole alignment angle is shown in \figref{fig:C3_orientation} and follows the same pattern: suppression for $\Theta_{\uvec{n}_3} < 40^\circ$ (up to $43\%$) and overestimation for $\Theta_{\uvec{n}_3} > 50^\circ$ (up to $10 \%$). We also plot \emph{Chimera} maps simulated to have an unusually planar octopole similar to the observed one, defined in \secref{sec:Chimera_APS}. These \emph{Chimera} maps show a stronger suppression in recovered $\hat C_3^{\rm (M)}$ from cut-sky maps where the octopole plane is masked significantly by the mask (up to $53\%$).  The suppression observed for the cut-sky SMICA octopole lies below the $1.7\sigma$ band for these \emph{Chimera} maps with a planar octopole. The same procedure is repeated for $N_{\rm side}$ = 32 and 16, for both the quadrupole and octopole, and we observe higher maximum suppression in power (up to $55\%$) due to the larger mask.

\begin{figure}
    \centering
    \includegraphics[width=\linewidth]{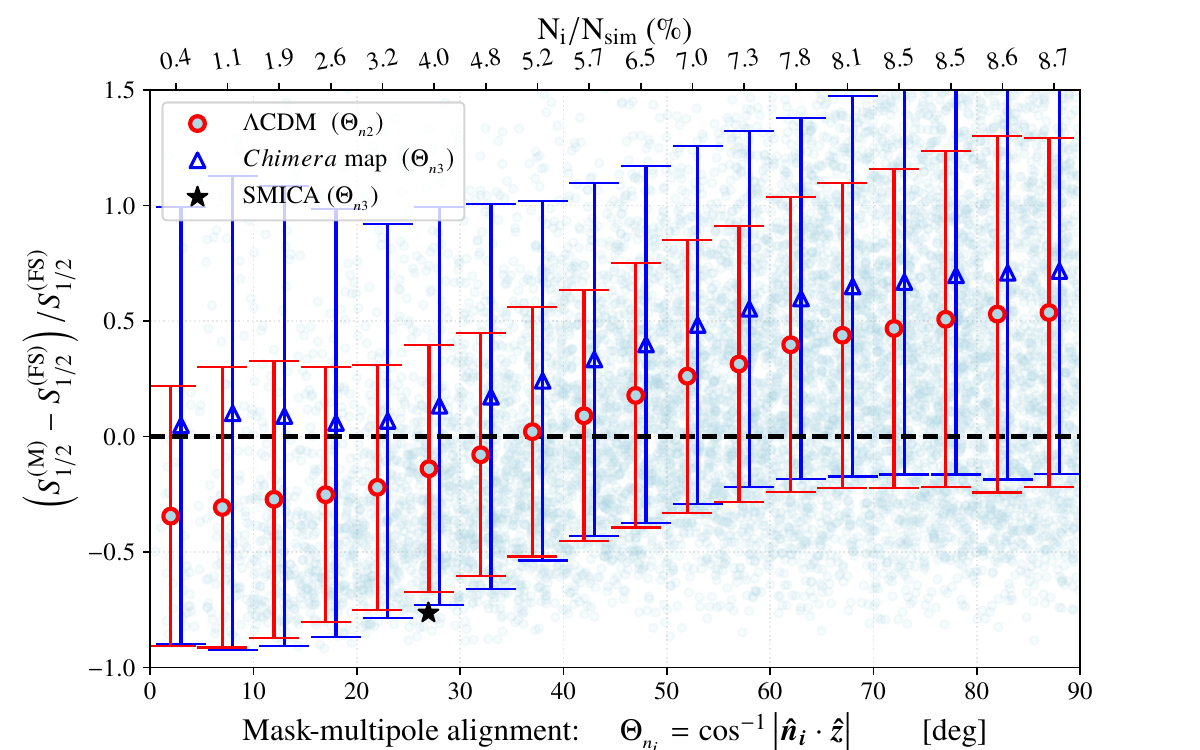}
    \caption{Fractional change in \shalf{1/2} due to masking, $(S_{1/2}^{(\rm M)}-S_{1/2}^{(\rm FS)})/S_{1/2}^{(\rm FS)}$, as a function of the mask--multipole alignment angle, $\Theta_{\uvec{n}_i}$. Light blue points show individual SI \lcdm simulations as a function of the quadrupole alignment, $\Theta_{\uvec{n}_2}$, and red circles show their means in $5^\circ$ bins, with error bars indicating the $1\sigma$ scatter. The cut-sky \shalf{1/2} is suppressed when the multipole plane lies close to the Galactic cut ($\Theta \lesssim 40^\circ$) and elevated at larger angles. Blue triangles show the same for \emph{Chimera} maps with a lower $\mathcal{C}_2$ and a planar octopole, as a function of the octopole alignment, $\Theta_{\uvec{n}_3}$. The maximum mean suppression ($\sim 35\%$) is weaker than the maximum mean overestimation ($\sim 55\%$), so the ensemble average is positive, and the \emph{Chimera} maps are shifted further upward with no average suppression. The black star marks the observed cut-sky SMICA map, which lies about $1\sigma$ below the \emph{Chimera} mean at its alignment angle.}
    \label{fig:shalf_orientation}
\end{figure}

The recovered amplitudes $\hat{C}_4$ and $\hat{C}_5$ likewise depend on how close $\uvec{n}_\ell$ lies to $\uvec{z}$, although both the suppression and the overestimation weaken as the multipole order increases and the degrees of freedom grow. We also test whether the lack of large-angle correlation is related to this mask--multipole alignment. For the \lcdm simulations, the cut-sky \shalf{1/2} is strongly correlated with the orientation of the quadrupole plane (\figref{fig:shalf_orientation}). From the \emph{Chimera} maps with a lower $\mathcal{C}_2$ and a planar octopole, cut-sky \shalf{1/2} is correlated with the octopole plane's alignment with the galactic cut, $\Theta_{\uvec{n}_3}$. The observed reduction for the SMICA map from the full-sky \shalf{1/2} to the cut-sky \shalf{1/2} value is $1\sigma$ away from the ensemble mean suppression at $\Theta_{\uvec{n}_3} = 27^\circ$. 
Interestingly, the maximum suppression of \shalf{1/2} ($\sim 35\%$) is much weaker than the maximum overestimation ($\sim 55\%$); thus, a larger fraction of the simulated maps have elevated cut-sky \shalf{1/2}, which is expected; see \appref{app:shalf_mask} for details. 

\paragraph*{Rotated-then-cut maps:} A related test of whether the lack of large-angle correlation and power is related to the orientation of the Galactic cut rotates the observed full-sky map, applies the same mask, and counts how often the recovered $\hat C_2^{(\rm M)}$, $\hat C_3^{(\rm M)}$ and \shalf{1/2} fall below the observed cut-sky values \citep{copi_no_2009, natale_is_2019}. The orientation-dependent bias explains why this RTC map test understates the importance of the mask: most rotations place the planes away from the cut. We discuss this further in \appref{app:rtc}.

In this section we showed that \emph{pseudo-$C_\ell$-like non-optimal estimators are biased when measuring the amplitudes of the lowest multipoles, with a bias that depends on the alignment between the mask and the multipole plane}. Optimal estimators such as QML are biased in the same way when the cut covers a large part of the sky \citep{pontzen_cut-sky_2010}. The cut-sky $\hat{C}_2$, $\hat{C}_3$ and \shalf{1/2} do not represent the true full-sky properties, and \emph{the observed cut-sky \shalf{1/2} anomaly may be an estimator artefact arising from the masking of the quadrupole and octopole planes}.

\section{Conclusion} \label{sec:Conclusion}

The lack of large-angle correlations anomaly, i.e., $C(\theta)\approx 0$ at $\theta > 60^\circ$ on the cut-sky CMB, has persisted through COBE, WMAP and Planck, and has been used to argue that the CMB violates statistical isotropy (SI). The \shalf{1/2} from the observed cut-sky CMB pseudo-$C_\ell$ is a factor of $27$ below the fiducial \lcdm value, and only $0.2\%$ of \lcdm realisations have a lower value ($2.9\sigma$). We examined the origin of this anomaly in harmonic space using the Planck PR3 SMICA map. 

\textbf{The anomaly is set by the low quadrupole and octopole.} Once $\ell=2,3$ are removed, the observed cut-sky \emph{truncated} correlation function follows the \lcdm curve and is no longer anomalous, $p\approx 39\%$. We find that \shalf{1/2} correlates more strongly with $C_2+C_3$ ($\rho\approx 0.95$) than with either multipole alone. Therefore, an \shalf{1/2} value as low as the observed one requires power in both multipoles to be low simultaneously. In particular, any SI sky lacking quadrupole and octopole power is expected to show low correlation at large angles. This relates the loss of large-angle correlation to loss of large-angle power. 

Moreover, since the \shalf{1/2}-matrix is dominated by diagonal and near-diagonal terms of the lowest multipoles, the magnitude of the \shalf{1/2} value for any SI realisation is set by the lowest multipole with the largest variance ($\hat C_\ell$). The observed cut-sky power spectrum has low measured power in the quadrupole and octopole,\footnote{low compared to \lcdm prediction} and hence the \shalf{1/2} value is dominated by the $\mathcal{S}_{44}$ and $\mathcal{S}_{55}$ elements of the \shalf{1/2} matrix, which are always small compared to \lcdm's $\mathcal{S}_{22}$. 

\textbf{Minimisation of \shalf{1/2}.}
We further show that the cancellation between $\ell\leq5$ and higher multipoles that CHSS09 interprets as tuning is a generic feature of the \shalf{1/2} matrix whenever $C_2$ and $C_3$ are low. We develop the analytical minimisation framework to explain the discrepancies noted by CHSS09. The discrepancy found when minimising \shalf{1/2} appears in all of our SI realisations, because the theoretical spectrum is smooth while a random realisation is not. 

The minimisation formalism we developed also shows that the \shalf{1/2} value can not be reduced beyond a certain lower bound (minima) by varying a single multipole's power. The power in all \lcdm $C_\ell$ lies close to its minimiser, except for $C_2$, which is much higher than $C_2^{{}^{\min}}$. This again shows that for the fiducial \lcdm power spectrum, the contributions to $C(\theta)$ from all $C_\ell$, $\ell>2$, are cancelled by contributions from other multipoles. The pair minimisation shows that \shalf{1/2} has a valley at low $C_2$ and $C_3$, and that the suppressed cut-sky powers coincidentally lie close to its minimiser.

\textbf{No SI violation is required.}
We modify the \lcdm APS by replacing $C_2$ and $C_3$ with the observed cut-sky values (\emph{Chimera} APS). SI CMB map simulations generated from the \emph{Chimera} APS raise the $p$-value of the observed \shalf{1/2} to about $16.8\%$. This supports our inferences from \secref{sec:QO_depend} and  \secref{sec:low_multipole_depend} that the large-angle correlations (\shalf{1/2}) in the CMB are expected to be small, with reduced power in the quadrupole and octopole. More importantly, the simulation results also show that \emph{the observed cut-sky anomaly can be wholly accounted for by the observed deficit of power in the lowest multipoles, $\ell=2,3$, raising the probability of the observed \shalf{1/2} to $31\%$}. 
We conclude that any reasonable model \citep[e.g.][]{2021A&A...655A..70M, 2024JCAP...06..001G, LQC_ashtaker, Agullo:2021oqk, 2018arXiv180905924B} or systematic \citep{pontzen_cut-sky_2010} that reduces the power in the lowest multipoles relative to the \lcdm expectation can explain the observed \shalf{1/2} anomaly.

\textbf{Statistical anisotropy alone cannot explain the low \shalf{1/2} anomaly.} 
For a fixed APS, statistical anisotropy (nSI) can only lower $\ensemble{\hat{S}_{1/2}}$ by reducing the bias term. Optimising over physically realisable off-diagonal terms in the Gaussian covariance matrix for the \lcdm APS lowers $\ensemble{\hat{S}_{1/2}}$ by a small amount and raises the $p$-value from $0.2\%$ to $1.5\%$, leaving the anomaly above $2\sigma$ even under these extreme correlations. This is smaller by an order of magnitude than the improvement ($p \approx 16\%$) obtained by lowering $C_2$ and $C_3$ within an SI universe. \emph{Recovering a higher $p$-value therefore requires suppressing the low-$\ell$ power, although a combined model with both a modified APS and nSI effects cannot be ruled out.} Since \shalf{1/2} responds weakly to nSI, it is a poor discriminator between SI and nSI CMB.

\textbf{The mask biases the recovered low multipoles.} 
In SI CMB map simulations, we found that the pseudo-$C_\ell$ estimator suppresses the cut-sky power for lower multipoles with respect to the full-sky power, when their multipole plane lies within $\approx 50^\circ$ of the Galactic cut and overestimates them at larger angles. The cut-sky estimator is unbiased only when averaged over orientations and under the assumption of Statistical Isotropy. This would mean that the mask biases the cut-sky estimator when a large part of the sky is masked, and this accounts for the mask dependence in the observed CMB, found by \citet{pontzen_cut-sky_2010}, \citet{gruppuso_two-point_2014} (which uses the QML estimator) and \citet{herold_nearly_2026}. As the sky fraction reduces, the maximum suppression observed in the ensemble simulations increases; thus, the inferred power in lower multipoles is suppressed due to larger masks. Because most rotated maps place the quadrupole--octopole plane away from the mask, the rotated-then-cut test of CHSS09 measures only the rarity of the observed alignment. 

For the observed sky, where both planes are inclined by $\approx30^\circ$ to the cut, the observed losses $\approx40\%$ and $\approx60\%$ lie in the $1\sigma$ and $1.7\sigma$ bands. 
The bias due to the mask thus accounts for part of the anomaly: suppression of \shalf{1/2} on the observed cut-sky CMB maps compared to the full-sky estimates.  The remainder follows from the intrinsically low full-sky quadrupole, which any explanation must reproduce, for instance, a truncated primordial spectrum \citep{2021A&A...655A..70M}. Smaller masks, enabled by better foreground modelling, reduce the bias directly, as observed by \citet{herold_nearly_2026} for $1\%$ masks. We conclude that the lack of large-angle correlation reflects the low power in the lowest multipoles, which is partly an estimator artefact of masking, and that an SI sky can explain the observed low \shalf{1/2}. This further supports the argument that \shalf{1/2} by itself is not a good statistic to detect violation of SI. 

\section*{Acknowledgments}

The authors thank Ujjwal Upadhyaya, Joann Jones and Mikel Martin Barandiaran for valuable discussions. 
A.T.~acknowledges support through a Junior Research Fellowship funded by the J.~C.~Bose Grant of the Anusandhan National Research Foundation (ANRF), India.
J.C.D.~is supported by the Spanish Research Agency (Agencia Estatal de Investigaci\'on), the Ministerio de Ciencia, Inovaci\'on y Universidades, and the European Social Funds through grant JDC2023-052152-I, as part of the Juan de la Cierva program.
D.M.~thanks the Raman Research Institute for support through a postdoctoral fellowship.
T.S.~acknowledges support from the J.~C.~Bose Grant of ANRF, India.
The authors acknowledge the use of the following publicly available software packages: \texttt{HEALPix} and \texttt{Healpy} \citep{2005ApJ...622..759G}, \texttt{CAMB} \citep{2000ApJ...538..473L}, \texttt{NaMaster} \citep{2019MNRAS.484.4127A}, \texttt{PolSpice} \citep{2001ApJ...548L.115S, 2004MNRAS.350..914C}, \texttt{COSMO} \citep{cosmo}, and \texttt{JuMP} \citep{jump}.

\bibliographystyle{mnras}
\bibliography{references}


\newpage

\onecolumn
\appendix

\section{Asymptotic form of the Legendre-product integral} \label{app:Ill_approx}

The integral of two Legendre polynomials ($\mathscr{I}_{\ell\ell'}(\mu)$) appearing in \eqnref{eq:I_ll_matrix}, using $\mu = \cos\vartheta_0$ is  given by
\begin{equation}
    \mathscr{I}_{\ell\ell'}(\vartheta_0) = \int_{\vartheta_0}^{\pi} P_\ell(\cos\theta) P_{\ell'}(\cos\theta)\, \sin\theta \, \d \theta .
    \label{eq:Ill_theta}
\end{equation}
For large $\ell$ and $0 < \theta < \pi$, the Legendre polynomials have the asymptotic form \citep{szego1939orthogonal}:
\begin{equation}
    P_\ell(\cos\theta) = \sqrt{\frac{2}{\pi\,(\ell + \tfrac{1}{2})\sin\theta}}\; \cos\!\left[\left(\ell+\tfrac{1}{2}\right)\theta - \frac{\pi}{4}\right] + \mathcal{O}\!\left(\ell^{-3/2}\right).
    \label{eq:asymptotic_expansion}
\end{equation}
Defining $\Pi_\ell \equiv \sqrt{2\ell+1}$ and keeping only the leading-order term, the product in the integrand becomes
\begin{equation}
    P_\ell P_{\ell'} \sin\theta = \frac{4}{\pi\,\Pi_\ell\Pi_{\ell'}}\; \cos\!\left[\frac{\Pi_\ell^2 \, \theta}{2} - \frac{\pi}{4}\right] \cos\!\left[\frac{\Pi_{\ell'}^2 \,\theta}{2} - \frac{\pi}{4}\right].
\end{equation}
Using $\cos A \cos B = \tfrac{1}{2}\left[\cos(A-B) + \cos(A+B)\right]$ with
\begin{equation}
    A - B = (\ell-\ell')\,\theta \equiv \Delta_\ell\, \theta, \qquad
    A + B = (\ell+\ell'+1)\,\theta - \frac{\pi}{2} \equiv \Sigma_\ell\, \theta - \frac{\pi}{2},
\end{equation}
and $\cos(\Sigma_\ell\theta - \pi/2) = \sin(\Sigma_\ell\theta)$, the integral becomes
\begin{equation}
    \mathscr{I}_{\ell\ell'}(\mu) \approx \frac{2}{\pi\,\Pi_{\ell}\Pi_{\ell'}} \left[ \int_{\vartheta_0}^{\pi} \cos(\Delta_\ell\theta)\, \d\theta + \int_{\vartheta_0}^{\pi} \sin(\Sigma_\ell\theta)\, \d\theta \right].
    \label{eq:Ill_two_integrals}
\end{equation}

\paragraph*{Off-diagonal terms ($\ell \neq \ell'$).} For $\Delta_\ell \neq 0$, \eqnref{eq:Ill_two_integrals} integrates to
\begin{equation}
    \mathscr{I}_{\ell\ell'}(\mu) \approx \frac{2}{\pi\,\Pi_{\ell}\Pi_{\ell'}}
    \left( \left[\frac{\sin(\Delta_\ell\theta)}{\Delta_\ell}\right]_{\vartheta_0}^{\pi} - \left[\frac{\cos(\Sigma_\ell\theta)}{\Sigma_\ell}\right]_{\vartheta_0}^{\pi} \right).
\end{equation}
Since $\Delta_\ell$ is a non-zero integer, $\sin(\Delta_\ell\pi) = 0$, 
and since $|\Delta_\ell| < \Sigma_\ell$, the first term dominates, and the second term is $\mathcal{O}(\ell^{-2})$. For $\mu = 1/2$ ($\vartheta_0 = \pi/3$), we obtain \eqnref{eq:Ill_approx}, 
\begin{equation}
    \mathscr{I}_{\ell\ell'}(1/2) = -\frac{2}{\pi\,\Pi_{\ell}\Pi_{\ell'}}\, \frac{\sin[(\ell-\ell')\pi/3]}{\ell-\ell'} + \mathcal{O}\!\left( \ell^{-2} \right).
\end{equation}

\paragraph*{Diagonal terms ($\ell = \ell'$).} For $\Delta_\ell = 0$, the first integral in \eqnref{eq:Ill_two_integrals} is simply $\pi - \vartheta_0$, while the second is $\mathcal{O}(\ell^{-2})$. Hence, to leading order,
\begin{equation}
    \mathscr{I}_{\ell\ell}(\mu) \approx \frac{2(\pi - \vartheta_0)}{\pi\,\Pi_{\ell}^2} \quad\Longrightarrow\quad \mathscr{I}_{\ell\ell}(1/2) \approx \frac{4}{3\,\Pi_{\ell}^2} \propto \ell^{-1}.
\end{equation}

\section{Multipole dependency of \texorpdfstring{\shalf{1/2}}{S-half}} \label{app:plots}

\begin{figure}
    \centering
    \includegraphics[width=0.7\linewidth]{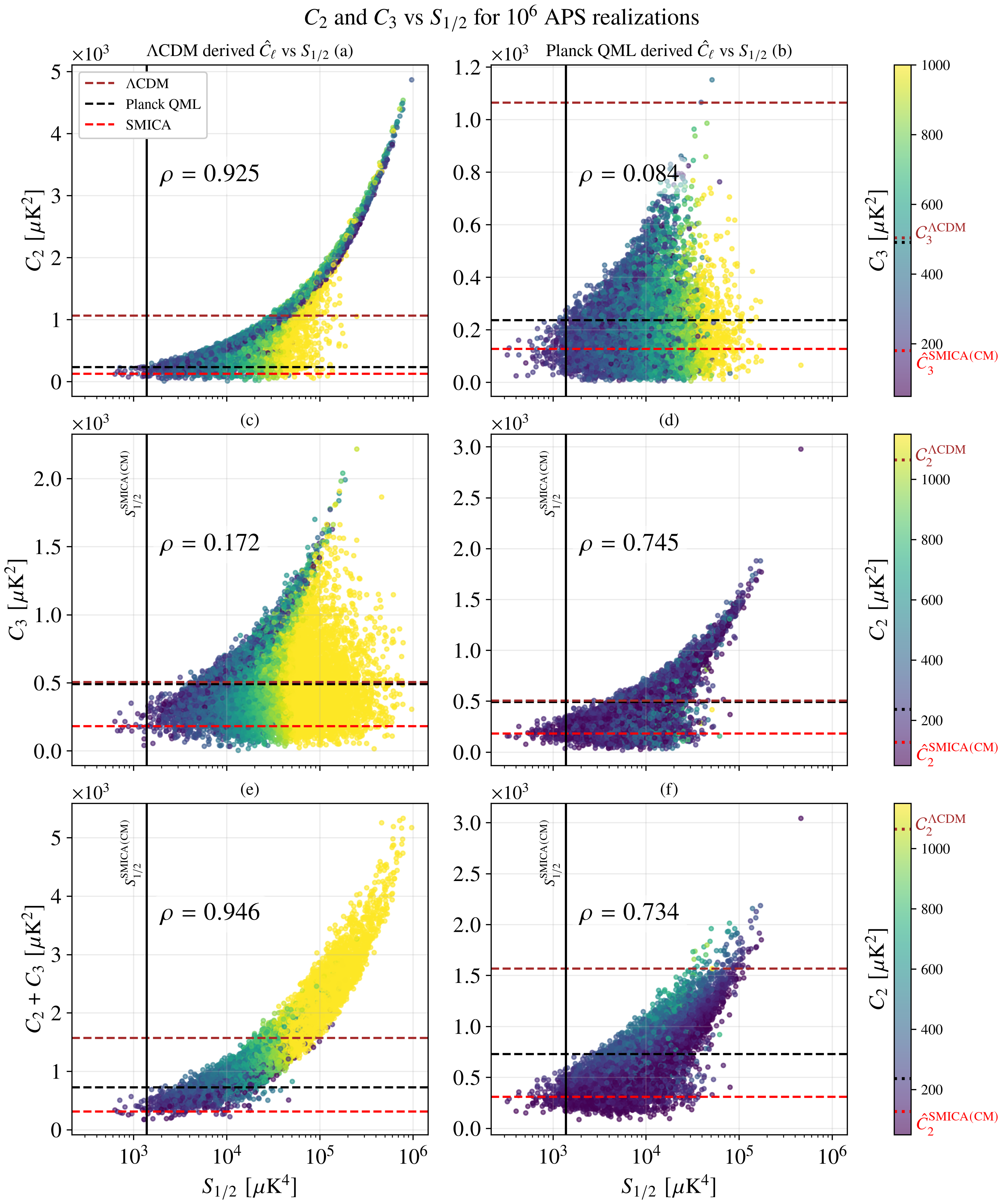}
    \caption{Scatter of $C_2$ (top), $C_3$ (middle) and $C_2+C_3$ (bottom) against \shalf{1/2} for $10^6$ realisations derived from the fiducial \lcdm APS (left, a, c, e) and from the Planck QML APS (right, b, d, f). Points are colored by $C_3$ in the top row and by $C_2$ in the other rows. Horizontal dashed lines mark the corresponding values for \lcdm (brown), Planck QML (black) and cut-sky SMICA (red). The solid vertical line marks the observed cut-sky SMICA \shalf{1/2}. Each panel gives the Spearman rank correlation coefficient $\rho$ (dimensionless). The $C_3$--\shalf{1/2} correlation depends on the assumed quadrupole power ($\rho=0.17$ for \lcdm, $0.73$ for QML), whereas $C_2+C_3$ is strongly correlated in both cases.}
    \label{fig:C2_C3_cov}
\end{figure}

\begin{figure}
    \centering
    \includegraphics[width=0.6\linewidth]{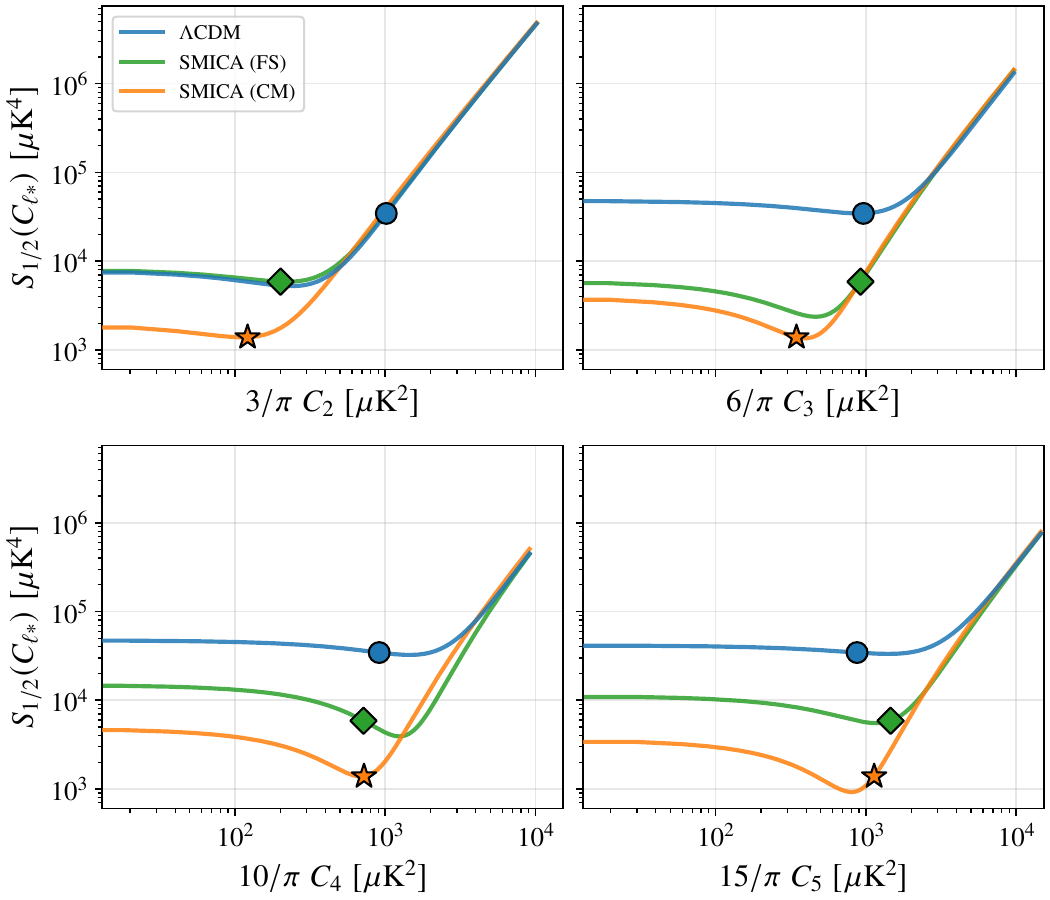}
    \caption{Dependence of \shalf{1/2} on the power of a single active multipole, $\ell^* \in \{2,3,4,5\}$ for \lcdm, full-sky SMICA (FS) and cut-sky SMICA (M) APS, while all other $C_\ell$ are held fixed. The horizontal axis is $\ell^*(\ell^*+1)C_{\ell^*}/2\pi$. In the \lcdm case, $C_\ell$ for $\ell \geq 3$ lies close to its \shalf{1/2} minimiser, whereas $C_2$ lies far above $C_2^{{}^{\min}}$. Lowering $C_2$ is therefore required to reduce the expected \shalf{1/2}, as in the observed full-sky CMB.}
    \label{fig:S_half_parabolas}
\end{figure}

\begin{figure*}
    \centering
    \includegraphics[width=\linewidth]{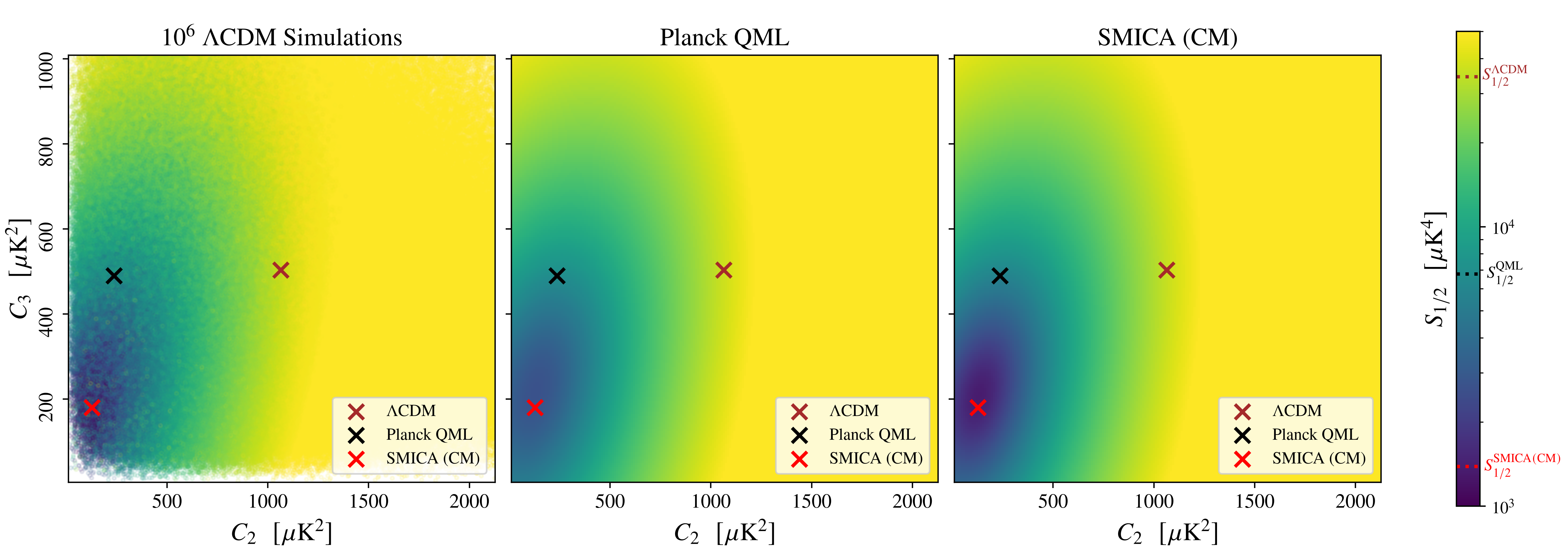}
    \caption{\emph{Middle and right:} Same as \figref{fig:C2_vs_C3_heatmap} for the Planck QML APS and the cut-sky SMICA pseudo-$C_\ell$, respectively. \emph{Left:} $\hat C_2$ and $\hat C_3$ for $10^6$ \lcdm realisations, colored by their \shalf{1/2}.  All panels share one logarithmic colour scale. Crosses mark the $(C_2, C_3)$ of the \lcdm model (brown), Planck QML (black) and cut-sky SMICA (red). In every case, including simulated maps with  \lcdm-derived $C_\ell$, the valley of low \shalf{1/2} lies at low $C_2$ and $C_3$, near the observed cut-sky values.}
    \label{fig:C2_C3_heatmap}
\end{figure*}

This appendix collects supporting figures for \secref{sec:QO_depend} and \secref{sec:low_multipole_depend}.  \figref{fig:C2_C3_cov} gives the rank correlations of \shalf{1/2} with $C_2$, $C_3$ and $C_2+C_3$ for $10^6$ realisations and shows that the $C_3$--\shalf{1/2} correlation depends on the assumed quadrupole power ($\rho=0.17$ for \lcdm, $0.73$ for QML). \figref{fig:S_half_parabolas} shows the quadratic dependence of \shalf{1/2} on a single multipole for $\ell =2, 3, 4, 5$. It can be observed that for the \lcdm APS, $C_\ell$ for $\ell \geq 3$ lie close to its \shalf{1/2} minimiser, whereas $C_2$ lies far above $C_2^{{}^{\min}}$.
\figref{fig:C2_C3_heatmap} shows how \shalf{1/2} varies with $C_2$ and $C_3$ for three underlying spectra: for the Planck QML APS and the cut-sky SMICA pseudo-$C_\ell$ and for $10^6$ \lcdm SI realisations. In every case, including simulated maps with  \lcdm-derived $C_\ell$, the valley of low \shalf{1/2} exists at low $C_2$ and $C_3$, near the observed cut-sky values.

\section{\texorpdfstring{\shalf{1/2}}{S-half} estimation from masked maps}\label{app:shalf_mask}

\begin{figure*}
    \centering
    \includegraphics[width=\linewidth]{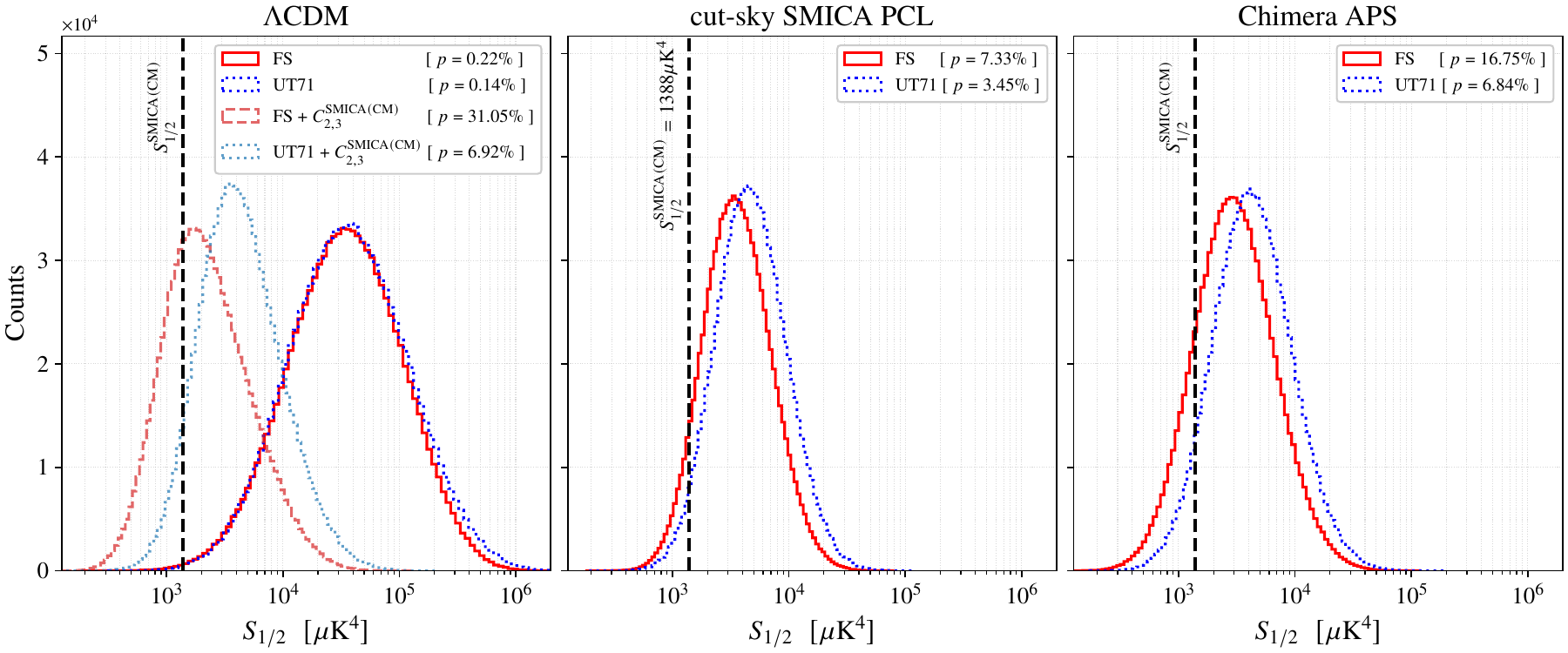}
    \caption{Distributions of \shalf{1/2} from $10^6$ SI map realisations of three input APS: the best-fit \lcdm spectrum (left), the cut-sky SMICA PCL (middle) and the \emph{Chimera} APS (right). In each panel, distributions are shown for \shalf{1/2} computed from the full-sky APS of each realisation (FS) and the cut-sky PCL of the same realisation after applying the Planck common mask (UT71). In the left panel, we additionally show realisations in which $C_2$ and $C_3$ of the \lcdm spectrum are replaced by the SMICA cut-sky values, $C^{\rm SMICA(CM)}_{2,3}$. The vertical line marks the observed cut-sky value, $S^{\rm SMICA(CM)}_{1/2} = 1{,}388\,\mu{\rm K}^4$, and the legends give the fraction of realisations with \shalf{1/2} below it ($p$-value). For the \lcdm spectrum, the FS and cut-sky $p$-values are similar, whereas for the observed SMICA PCL and \emph{Chimera} spectra, masking shifts the distribution to larger \shalf{1/2} and lowers the $p$-value.}
    \label{fig:masked_S_half_dist}
\end{figure*}

Masking regions of the sky inherently increases the variance of estimated APS and $C(\theta)$; this has significant effects on the \shalf{1/2} distributions from cut-sky maps.
In \figref{fig:masked_S_half_dist} we observe that for \lcdm-derived SI maps, the full-sky APS and the cut-sky PCL give nearly equivalent \shalf{1/2} distributions and similar $p$-values. However, for maps derived from the observed common-masked SMICA PCL and from the \emph{Chimera} APS, both of which produce much smaller \shalf{1/2} values, the cut-sky distribution is shifted to larger values than the full-sky one. This shift arises because \shalf{1/2}, being quadratic in the $\hat{C}_\ell$, is a biased quantity even when the $\hat{C}_\ell$ themselves are unbiased.

The cut-sky estimate of the correlation function is unbiased for SI maps, $\langle \hat{C}(\theta) \rangle = \mathcal{C}(\theta)$, but \shalf{1/2} is quadratic in $\hat{C}(\theta)$. Taking the ensemble average of \eqnref{eq:S_half} gives
\begin{equation}
    \langle \hat{S}_{1/2} \rangle
    = \int_{-1}^{1/2} \big\langle \hat{C}^2(x) \big\rangle \, \d x
    = S_{1/2}\big[\mathcal{C}(\theta)\big] + \int_{-1}^{1/2} \mathrm{Var}\big[\hat{C}(x)\big] \, \d x,
    \label{eq:S_half_bias}
\end{equation}
where $x = \cos \theta$, $S_{1/2}[\mathcal{C}(\theta)]$ is the value for the ensemble mean or underlying correlation function. The second term is the bias in \shalf{1/2}, and since the integrand is non-negative, for any estimator and any mask, $\hat{S}_{1/2}$ is always biased high. Expanding $\hat{C}(\theta)$ in $\hat C_\ell$ (\eqnref{eq:Legendre_expansion}), the variance for a full-sky SI map, $\mathrm{Cov}(\hat{C}_\ell, \hat{C}_{\ell'}) = 2\mathcal{C}_\ell^2\, \delta_{\ell\ell'}/(2\ell+1)$, and
\begin{equation}
    \mathrm{Var}\big[\hat{C}^{\rm (FS)}(\theta)\big] = \sum_\ell \frac{2\ell+1}{8\pi^2} \, \mathcal{C}_\ell^2 \, P_\ell^2(\cos\theta).
    \label{eq:S_half_bias_FS}
\end{equation}
For a masked map, the PCL estimator has a larger variance (approximately by $f_{\rm sky}^{-1}$) and non-zero covariance between neighbouring multipoles, which increases $\mathrm{Var}[\hat{C}(\theta)]$ at all $\theta$ and hence $\text{bias}_{1/2}^{(\rm M)} > \text{bias}_{1/2}^{\rm (FS)}$.

The importance of this bias depends on how small $C(\theta)$ is at large angles. For the \lcdm APS, $C(\theta)$ is large at $\theta > 60^\circ$ and $S_{1/2}[C(\theta)]$ dominates $\langle \hat{S}_{1/2} \rangle$, so the additional variance from masking changes the distribution only slightly. For the SMICA PCL and the \emph{Chimera} APS, $C(\theta) \approx 0$ at $\theta > 60^\circ$, so $S_{1/2}[C(\theta)]$ is small, while $\mathrm{Var}[\hat{C}(\theta)]$ is not. The bias then dominates $\langle \hat{S}_{1/2} \rangle$, and the mask-induced increase in variance shifts the cut-sky distribution to significantly larger values.

\subsection{Rotated then cut method}\label{app:rtc}
\begin{figure}
    \centering
    \includegraphics[width=0.5\linewidth]{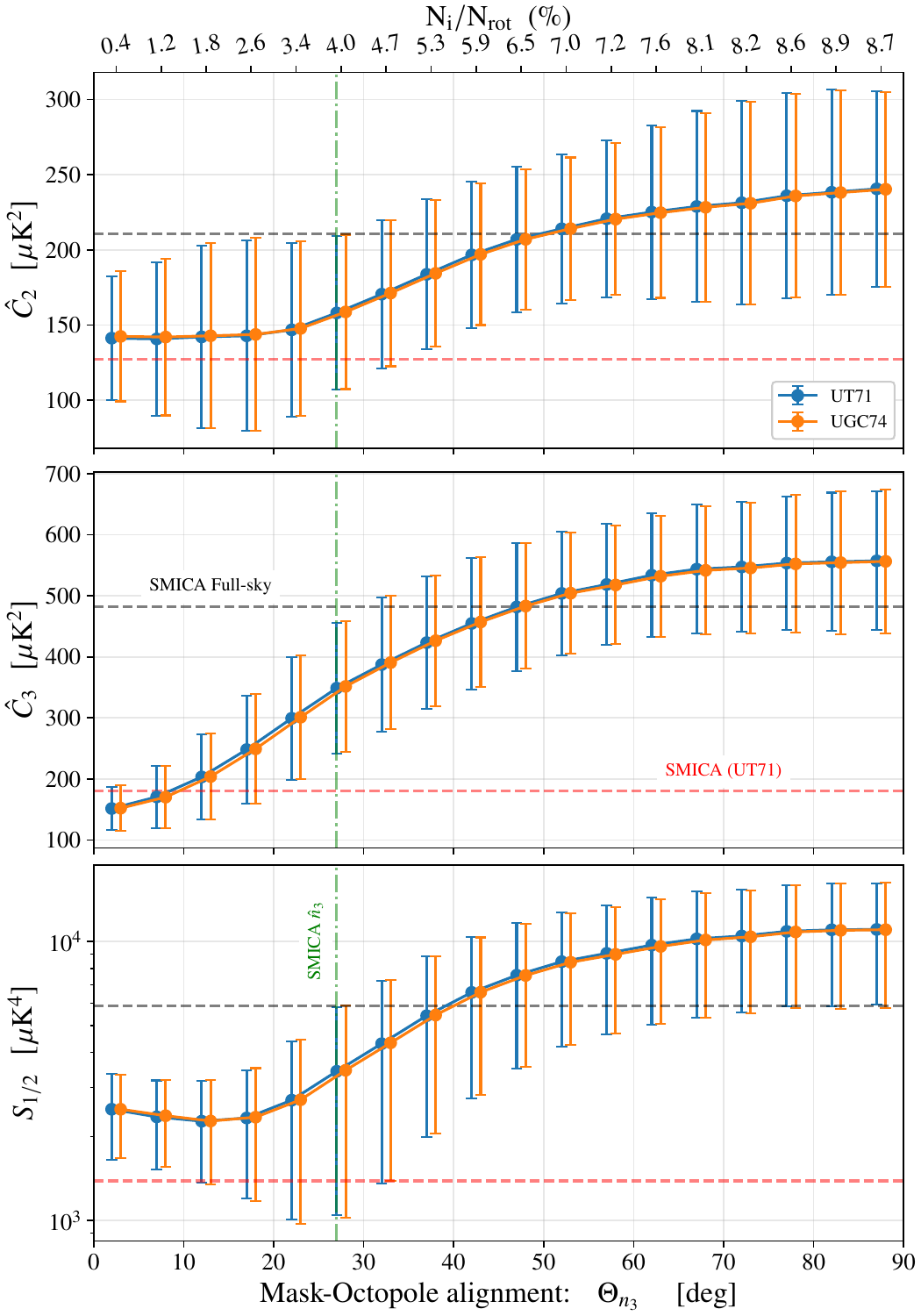}
    \caption{Recovered quadrupole power $\hat{C}_2$ (top), octopole power $\hat{C}_3$ (middle) and \shalf{1/2} (bottom) for rotated-then-cut (RTC) Planck PR3 SMICA map, as a function of the angle $\Theta_{\uvec{n}_3}$ between the octopole axis and the Galactic cut ($10^5$ rotations). Results are shown for the Planck common mask UT71 (blue) and the corresponding Galactic cut UGC74 (orange) masks; points give the mean in $5^\circ$ bins of $\Theta_{\uvec{n}_3}$ along with the $1\sigma$ standard deviation in the recovered values for the RTC maps in each bin. The top axis gives the percentage of rotations, $N_i/N_{\rm rot}$, falling in each bin. Grey dashed lines show the full-sky SMICA values, red dashed lines the cut-sky SMICA (UT71) values, and the green dash-dotted line the orientation of the actual SMICA octopole axis. All three quantities are strongly suppressed when the quadrupole--octopole plane is closely aligned with the Galactic cut, a configuration that occurs in only a small fraction of uniform rotations.}
    \label{fig:rotated_smica}
\end{figure}

Another test of whether the lack of large-angle correlation or power is related to the alignment of the Galactic cut is to rotate the observed full-sky CMB map, apply the same mask, and compare the recovered $\hat{C}_{\ell}^{(\rm M)}$ and \shalf{1/2} with those of the initial cut-sky map \citep{natale_is_2019}. CHSS09 found that, in these rotated-then-cut (RTC) maps, only about $7.6\%$ had a lower quadrupole power, $2.5\%$ a lower octopole power, and about $2\%$ a lower \shalf{1/2}. This test concludes that an arbitrarily oriented mask is unlikely to reproduce the observed anomaly, and that the alignment of the quadrupole and octopole with the Galactic cut is only moderately important. This conclusion does not follow. Under uniform rotations, most RTC maps have the quadrupole--octopole plane oriented away from the mask: about $70\%$ have $\Theta_{\uvec{n}_3} > 45^\circ$, where the bias is small or positive (\figref{fig:C3_orientation}) and very few rotated maps have the multipole plane inclined along the Galactic cut, where suppression is expected. The comparison therefore tests only how rare the observed alignment is. We repeat the RTC procedure on the foreground-cleaned full-sky Planck PR3 SMICA map (\figref{fig:rotated_smica}) and find a prominent suppression of $C_2$, $C_3$ and \shalf{1/2} when the closely aligned quadrupole and octopole planes are inclined close to the Galactic cut of the Common mask, so these quantities depend strongly on the alignment with the cut.

\end{document}